\documentclass[12pt]{article}

\usepackage{latexsym}

\usepackage[font=small,labelfont=bf]{caption}

\usepackage{graphics}
\usepackage{graphicx}
\usepackage{epstopdf}
\usepackage{amssymb}
\usepackage{caption}
\usepackage{subcaption}
\usepackage{tabularx}
\usepackage{gensymb}
\usepackage{mathtools,amsmath,amssymb,mathrsfs,color,esint}
\usepackage{array}
\usepackage{makecell}
\usepackage{float}
\usepackage{dcolumn}
\usepackage{hyperref}
\usepackage{multirow}
\usepackage{xcolor}

\begin{document}

\title{Polarized indirect images of equatorial emission around regular compact objects}

\author{
Tsanimir Angelov$^{1}$\footnote{E-mail: \texttt{tsangelov@phys.uni-sofia.bg}}, \,
Rasim  Bekir$^{1}$\footnote{E-mail: \texttt{rbekir@uni-sofia.bg}}, \,
Galin Gyulchev$^{1,2}$\footnote{E-mail: \texttt{gyulchev@phys.uni-sofia.bg}},  \, \\
Petya Nedkova$^{1}$\footnote{E-mail: \texttt{pnedkova@phys.uni-sofia.bg}}, \,
Stoytcho Yazadjiev$^{1,3}$\footnote{E-mail: \texttt{yazad@phys.uni-sofia.bg}}\\ \\
 {\footnotesize${}^{1}$ Faculty of Physics, Sofia University ``St. Kliment Ohridski'',}\\
{\footnotesize 5 James Bourchier Boulevard, Sofia~1164, Bulgaria } \\
{\footnotesize${}^{2}$ Space Research and Technology Institute,}\\
{\footnotesize Bulgarian Academy of Sciences, Academic G. Bonchev 1, } {\footnotesize Sofia 1113, Bulgaria}\\
{\footnotesize${}^{3}$ Institute of Mathematics and Informatics,}\\
{\footnotesize Bulgarian Academy of Sciences, Academic G. Bonchev 8, } {\footnotesize Sofia 1113, Bulgaria}}
\date{}
\maketitle

\begin{abstract}

We investigate the polarization properties of indirect images of equatorial synchrotron emission in regular compact object spacetimes motivated by quantum gravity. We consider representative geometries with de Sitter and asymptotically Minkowski cores, whose parameter spaces encompass regular black holes and horizonless particle-like configurations. Employing an analytical model of a magnetized emitting fluid ring, we examine the morphology, polarized intensity, and electric vector position angle of the gravitationally lensed images. We demonstrate that horizonless regular geometries can give rise to multiple images of the same lensing order, as well as distinctive crescent-like images resulting from the merger of two lensed image branches. For certain emission configurations, the peak polarized intensity of the indirect images exceeds that of the direct image by more than an order of magnitude. Furthermore, for low inclinations and emitting rings near the compact object, images of different lensing orders may nearly coincide both in their apparent positions and polarization directions, potentially enhancing the observed polarized intensity.

\end{abstract}

\section{Introduction}

The formation of singularities in black holes and cosmology is an intrinsic problem in general relativity. Under physically reasonable assumptions, the classical singularity theorems predict the development of spacetime singularities in the course of gravitational collapse \cite{Penrose:1965}-\cite{Hawking:1970}. The emergence of singularities is generally regarded as an indication of the limitations of general relativity in the high-curvature regime, where quantum gravitational effects are expected to become significant.  There is a general agreement that including quantum gravity effects will lead to a resolution of the central singularity. Such ideas motivate the study of regular black holes in which the singularity is replaced by a regular core.

Regular black holes arise naturally in modified theories of gravity intended to describe effectively the high-curvature regime \cite{Perez:2017}-\cite{Nicolini:2006}. One of the early examples is the Bardeen  black hole produced by the collapse of charged matter violating the energy conditions \cite{Bardeen:1968}. The resulting spacetime contains a charged matter core in the interior of the event horizon instead of a singularity.

In another approach regular black holes are constructed phenomenologically by performing minimal modifications to the Kerr black hole. This is achieved by introducing a regularization parameter which suppresses the gravitational field at its extreme and leads to a geodesically complete spacetime with finite curvature invariants  \cite{Markov:1982}-\cite{Polchinski:1989}. Prominent examples of geometries constructed within this framework include the Hayward spacetime \cite{Hayward:2006}, its generalizations proposed by Frolov and Zelnikov \cite{Frolov:2016}-\cite{Frolov:2017}, and the Simpson–Visser spacetime \cite{Simpson:2019}. Depending on the regularization mechanism, the central region of the spacetime may exhibit different limiting geometries, approaching either a de Sitter core or flat Minkowski spacetime. Further related solutions include \cite{Dymnikova:1992}-\cite{Bonanno:2024} with topic developments summarized in the reviews \cite{Ansoldi:2008}-\cite{Lan:2023}.

A broad class of regular black hole geometries admits regimes in which the event horizon disappears, giving rise to globally regular, horizonless, particle-like solutions. The transition is controlled by the regularization parameter differentiating between ultracompact spacetimes and spacetimes without photon spheres. These particle-like geometries exhibit specific phenomenology revealing possible macroscopic quantum gravity effects. Previous studies of observational signatures which result from the gravitational lensing and the properties of the accretion disks in their vicinity include \cite{Schee:2015}-\cite{Eichhorn:2024}. In this work we focus on the polarization properties of the electromagnetic radiation in their background motivated by recent polarimetric observations of the galactic targets M87* and Sgr A* by the Event Horizon Telescope \cite{EHT1}-\cite{EHT8}.

We employ an analytical model in which the emitting region is approximated by a thin fluid ring orbiting the central compact object in the equatorial plane. The fluid is permeated by a uniform magnetic field and emits linearly polarized synchrotron radiation. Originally introduced by the Event Horizon Telescope Collaboration to describe the polarized emission from M87*  \cite{Narayan:2021}-\cite{Gelles:2021}, this model has proven remarkably successful in capturing the main qualitative features of the observed polarization pattern despite its simplicity.

The phenomenological fluid ring model has subsequently been employed in the investigation of a broad range of compact objects including black holes in modified theories of gravity \cite{Qin:2021}-\cite{Zhang:2022},  wormholes \cite{Delijski:2023}, naked singularities  \cite{Nedkova:2023}, and exotic stars \cite{Tamm:2025}. In a recent work we studied the polarization properties of the direct images resulting from the emission of the equatorial fluid ring around regular compact objects \cite{Angelov:2026}. We demonstrated that the regular particle-like solutions produce a second direct image of the fluid ring which is absent for black holes. The polarized intensity of this image may be amplified by several orders of magnitude leading to a possible observational signature.

This work expands our previous studies investigating also the properties of the indirect polarized images in regular particle-like spacetimes. The indirect images further reveal a rich phenomenology including multiple images, images with specific crescent-like geometry, sectors with amplification of the polarized intensity. We demonstrate that these properties are common for spacetimes with different geometry of the regular core considering examples with
 a Sitter core as well as such with Minkowski core.

The paper is organized as follows. In Section 2 we introduce the regular black hole spacetimes which we consider and discuss the parameter ranges corresponding to horizonless, particle-like configurations. In Section 3 we outline the theoretical framework for polarized synchrotron emission from a fluid moving in the equatorial plane, emphasizing the relevant polarimetric observables and their calculation. In Section 4, we develop a semi-analytical approach to the gravitational lensing of a circular emission source, which enables us to determine the multiplicity and morphology of the resulting images at different lensing orders. Focusing on the first-order indirect images, we identify the regions of the parameter space associated with distinct image configurations. In Section 5, we compare the indirect images with their Schwarzschild counterparts, restricting the analysis to image components present in both geometries. Section 6 examines the relative polarized intensities of the two indirect image components and compares them with those of the direct images. We demonstrate that, for certain magnetic field configurations, the polarized intensity of the indirect images can exceed that of the direct images by several orders of magnitude. In Section 7, we investigate the polarization properties of the crescent-like indirect images arising in particle-like geometries without photon spheres.  In the last section we summarize out results.

\section{Regular compact objects}

We consider a class of static spherically symmetric spacetimes possessing a general form of the metric
\begin{equation}\label{metric_reg}
    d s^2=-\left(1-\frac{2 m(r,\ell)}{r}\right) d t^2+\frac{d r^2}{\left(1-\frac{2 m(r,\ell)}{r}\right)}+r^2 \left(d\theta^2 + \sin^2\theta \phi^2\right).
\end{equation}
These geometries generalize the Schwarzschild black hole by introducing a mass function $ m(r,\ell)$ which depends on a scale parameter $\ell$ in addition to the radial coordinate. By choosing appropriately the mass function the spacetime may become completely regular replacing the central curvature singularity by a regular core. The parameter $\ell$ defines the length scale on which the regularization occurs. The modifications are most significant at high curvatures while at large distances the spacetime deviates minimally from the Schwarzschild black hole. For a certain range of the regularization parameter the spacetime contains an event horizon, thus describing a regular black hole.

One of the first studies of regular black holes was performed by Bardeen \cite{Bardeen:1968} considering the mass function 

\begin{equation}
    m(r, \ell)_{Bardeen}=\frac{m r^3}{\left[r^2+\left(2 m \ell^2\right)^{\frac{2}{3}}\right]^{\frac{3}{2}}}
\end{equation}
where $m$ is the ADM mass of the spacetime. A related geometry was subsequently proposed by Hayward \cite{Hayward:2006} generalizing the mass function to

\begin{eqnarray}
   m(r, \ell)_{Hayward} = \frac{m r^3}{r^3+2 m \ell^2}.
\end{eqnarray}
In these spacetimes the singularity is regularized by introducing a de Sitter core in the central region with mass density tending to a constant at the coordinate origin. For the mass function we have the expansion $m(r, \ell) = C(m, \ell)r^3 + O(r^4)$ as $r\rightarrow 0$, where $m$ is the ADM mass of the solution and $C(m, \ell)$ is a model-dependent coefficient which determines the effective de Sitter curvature at the regular center. Both geometries correspond to solutions to the  Einstein equations coupled to nonlinear electrodynamics provided the Lagrangian for the electromagnetic field is reconstructed appropriately \cite{AyonBeato:1998}-\cite{Ayon:2000}. For our purposes, however, we  will view them as a class of phenomenological models which ensure regularization of the curvature singularity irrespective of their physical interpretation.

Another regularization procedure proposes a central region which tends asymptotically to the Minkowski spacetime at small radii. Regular geometries with asymptotically Minkowski cores were constructed by Simpson and Visser adopting the exponential mass function \cite{Simpson:2019}

\begin{equation}
   m(r, \ell)_{Simpson} = m e^{-\ell/ r}.
\end{equation}
The mass function is chosen to suppress the curvature of the spacetime at the center where the mass density vanishes along with the algebraic curvature invariants. The peak of the matter distribution is reached at a small but finite distance thus leading to a hollow core in contrast to the Bardeen and Hayward geometries.

\begin{figure}[t!]
    \centering
    \includegraphics[width=10.0cm]{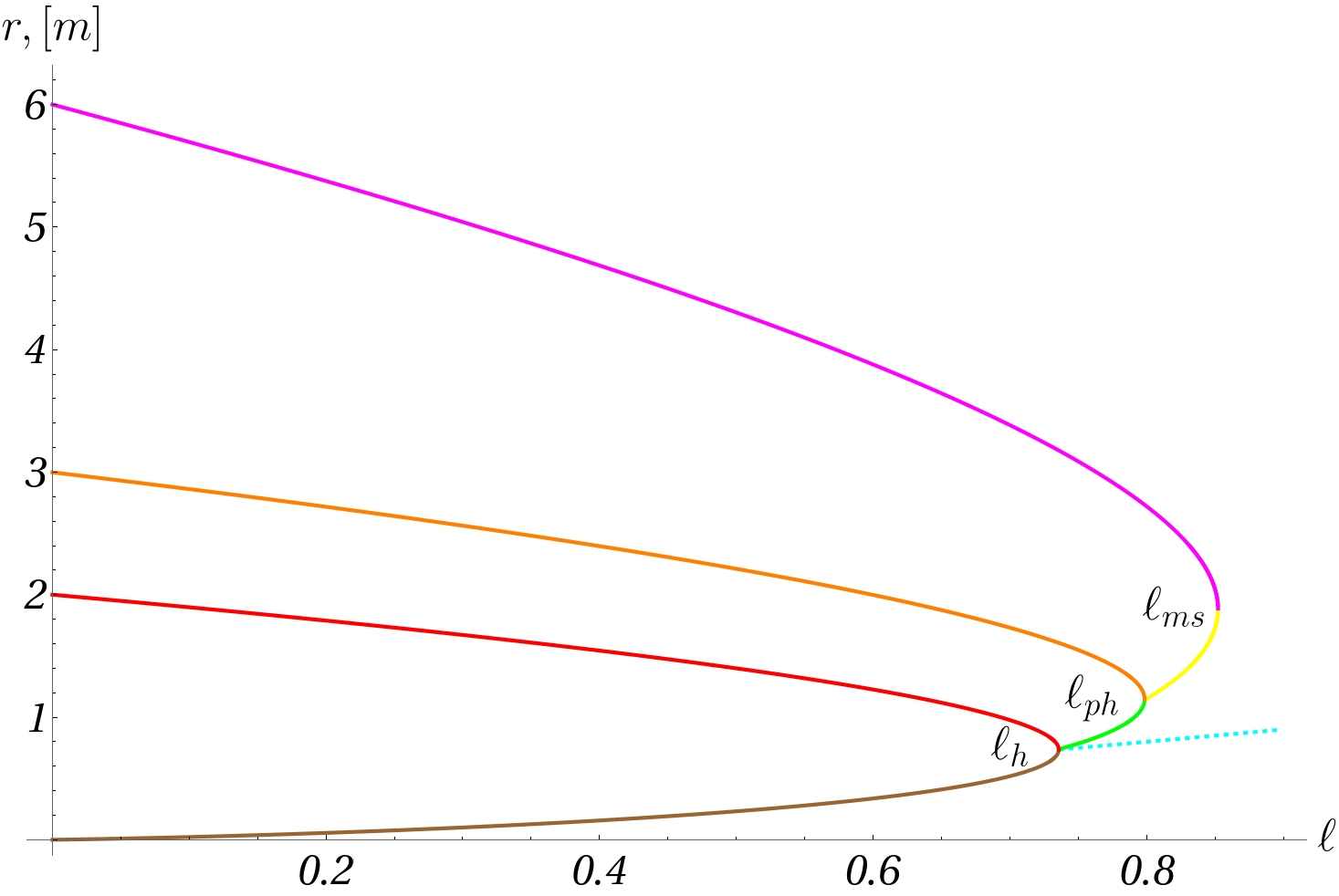}
        \caption{{Characteristic circular orbits and horizons for the Simpson spacetime. Two Killing horizons (brown and red lines) exist for $\ell<\ell_h$ and merge at $l_h=0.74$. The unstable and stable photon spheres are in orange and green, respectively, and they merge at $\ell_{ph}=0.80$. The marginally stable circular orbits are shown in yellow and purple merging at $\ell_{ms}=0.85$. The dashed cyan line denotes the location of the innermost possible circular orbits (ICOs) which are characterized with zero angular momentum $L=0$. For ultracompact particle-like geometries there exist stable circular orbits on the region between the ICO and the stable photon sphere (green), as well as after the outer marginally stable orbit (purple).
        }
        \label{Simpson_str}}
\end{figure}

\begin{table}[]
    \centering
      \begin{tabular}{|c|c|c|}
       \hline
       \thead{Critical scale parameter}&{{Hayward}}&{{Simpson}}
          \\  \hline
          
         \thead{ $\ell_h$ (horizons merge)}   &  \thead{$0.77$}&   \thead{$0.74$}
          \\  \hline

                   \thead{ $ \ell_{ph}$ (photon spheres merge)}   &  \thead{$0.95$}&  \thead{$0.80$}
          \\  \hline

                   \thead{ $\ell_{ms}$ (marginally stable orbits merge)}   &  \thead{$1.23$}&  \thead{$0.85$}
          \\  \hline

       \end{tabular}
      \caption{Critical values of the scale parameter $\ell$ for the Simpson and Hayward regular black holes and particle-like geometries.
      \label{crit_str}}      
    \end{table}

In this work we aim at studying the polarization properties of regular geometries. For our purposes, we focus on the Hayward and the Simpson spacetimes as representative examples for geometries with de Sitter and Minkowski cores. In our previous work \cite{Angelov:2026} we compared related phenomenological aspects of several regular geometries with de Sitter cores showing that they exhibit qualitatively similar behavior. This motivates the choice of a representative spacetime of each regularization class.

For the subsequent analysis, it is useful to express the regularization scale in dimensionless form by performing the substitution $\ell\rightarrow m\ell$ in the metric functions. The resulting dimensionless parameter $\ell$ governs the physical character of the compact object described by each geometry. When the regularization parameter is sufficiently small, the solutions describe non-singular counterparts of the Schwarzschild black hole. In this regime, the geometries possess two Killing horizons, provided that $\ell$ remains below a certain critical value $\ell_h$. Increasing the regularization parameter causes the two horizons to approach each other until they coincide at $\ell=\ell_h$ producing an extremal black hole configuration. Beyond this critical value, the horizons disappear. Within the black hole sector of the parameter space, the qualitative arrangement of circular geodesics outside the event horizon is analogous to that encountered in the Schwarzschild spacetime. In particular, the geometries admit an unstable photon sphere and a marginally stable timelike circular orbit.

For values of the regularization parameter satisfying $\ell>\ell_h$, the solutions no longer describe black holes but instead represent regular horizonless particle-like compact objects. Their properties can be further classified according to the existence of circular null geodesics. In the parameter range $\ell_h<\ell<\ell_{\mathrm{ph}}$, where $\ell_{\mathrm{ph}}$ is another critical value of the regularization parameter, the solutions belong to the class of ultracompact objects and admit two photon spheres. The inner photon sphere corresponds to stable circular photon trajectories, whereas the outer one is associated with unstable circular null geodesics. At the critical regularization parameter $\ell=\ell_{\mathrm{ph}}$ the two photon spheres coalesce. A further increase in $\ell$ leads to horizonless geometries that do not possess any light rings.

The transition from black hole configurations to regular particle-like objects is also accompanied by significant modifications in the structure of the circular timelike geodesics. In the horizonless sector, two distinct families of marginally stable circular orbits (MSCOs) are present until the regularization parameter reaches the critical value \(\ell=\ell_{\mathrm{ms}}\). At this point, the two families coincide and subsequently disappear. Consequently, for geometries characterized by \(\ell>\ell_{\mathrm{ms}}\), every existing timelike circular geodesic is stable.

A further characteristic property of the particle-like solutions concerns the existence of an innermost circular orbit (ICO). This orbit defines the smallest radial distance at which a circular timelike geodesic can exist. It is characterized by a vanishing conserved angular momentum with respect to an asymptotic observer. At radial distances smaller than the ICO radius, circular timelike geodesic motion is not permitted.

The evolution of the characteristic surfaces and circular orbits with the regularization parameter is illustrated in Fig. \ref{Simpson_str}. Since it follows the same qualitative pattern for  a larger class of related regular geometries  we restrict the graphical representation to the Simpson spacetime which serves as a representative example. The individual solutions studied in this work are distinguished by the numerical values of the critical regularization parameters governing the transitions between the different physical regimes. These values are summarized in Table 1.

Since in this work we study the propagation of electromagnetic radiation in regular spacetimes we should consider the effective potential governing null geodesic motion. Its radial profile provides essential information about the possible types of photon trajectories and the resulting gravitational lensing properties. For static and spherically symmetric geometries described by the metric ($\ref{metric_reg}$), the effective potential for photons takes the form

\begin{equation}
V_{\mathrm{eff}}
=
\frac{L^2}{r^2}
\left(1-\frac{2m(r,\ell)}{r}\right).
\end{equation}

In the black hole regime, the radial dependence of the effective potential outside the event horizon is qualitatively indistinguishable from that of the Schwarzschild solution. It exhibits a single local maximum associated with the presence of an unstable photon sphere. A more complex potential structure develops in the ultracompact horizonless regime, where two extrema are present. The minimum situated at smaller radial distances corresponds to the stable photon sphere, whereas the maximum located farther from the center determines the position of the unstable photon sphere. For particle-like solutions without light rings the effective potential becomes a monotonically varying function of the radial coordinate.

A distinctive property  of the particle-like geometries is the diverging behavior of the effective potential as the radial coordinate approaches zero. The resulting potential barrier prevents photons with nonzero angular momentum from reaching the center and enables their scattering back toward the asymptotic region. Such a feature is consistent with the anticipated emergence of repulsive gravitational effects associated with the quantum gravity mechanisms responsible for singularity regularization.  In contrast to black hole spacetimes, where photons crossing the event horizon are captured, regular particle-like geometries admit additional families of photon trajectories that probe the central regions of the spacetime. As demonstrated below, these trajectories give rise to characteristic gravitational lensing signatures.

\begin{figure}[h!]
    \centering
    \includegraphics[width=12.1cm]{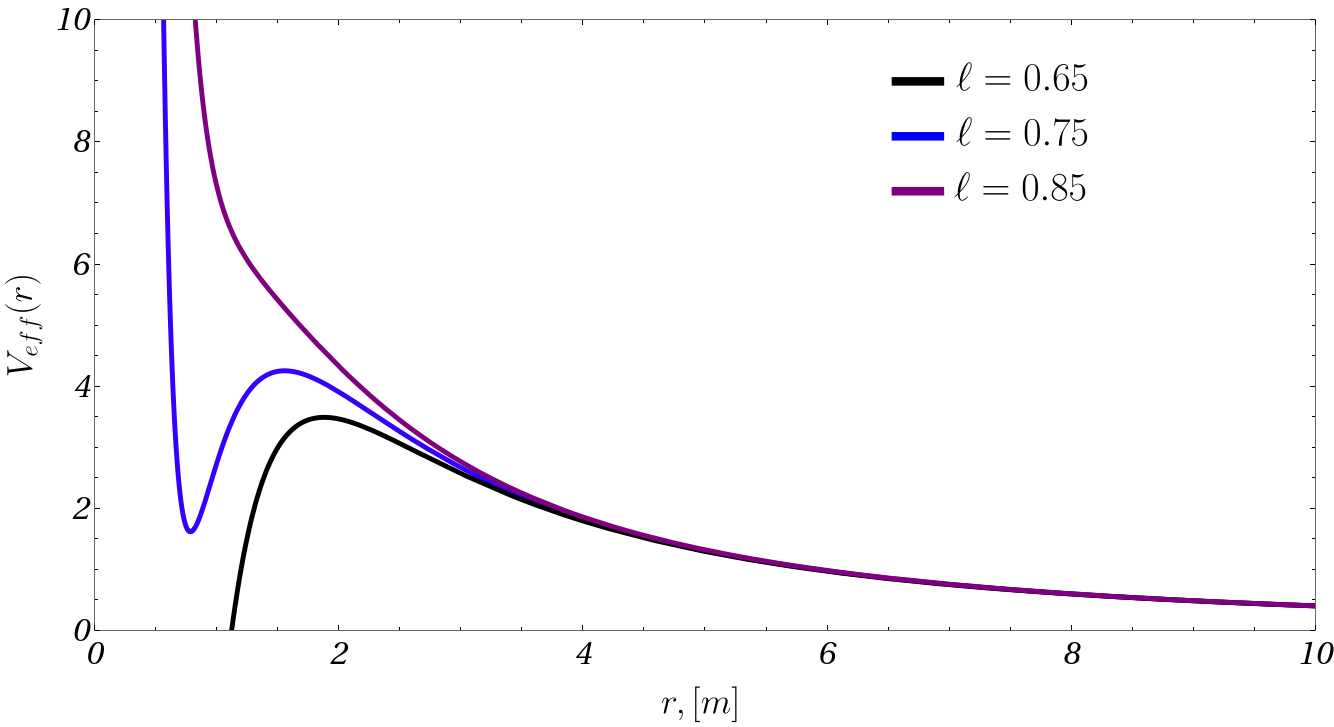}
    \caption{Behavior of the effective potential for the null geodesics in the Simpson spacetime. We illustrate the different physical regimes by showing regular black holes with scale parameter $\ell = 0.65$ in black, ultracompact particle-like solutions with scale parameter $\ell = 0.75$ in blue and particle-like solutions possessing no light rings in purple with $\ell = 0.85$. }
    \label{fig:SimpsonVeff}
\end{figure}

The radial profiles of the effective potential corresponding to the three physically distinct sectors of the parameter space are presented in Fig. \ref{fig:SimpsonVeff}. Since the properties of null geodesic motion are common for the regular geometries examined in this work, we choose the Simpson solution as a representative example.

\section{Polarized image of an equatorial emitting ring}

Our aim is to determine the observable polarization pattern produced by synchrotron radiation from a thin fluid ring confined to the equatorial plane of the regular particle-like geometries which we described in the previous section. We focus on two polarimetric characteristics of the resulting images, namely the intensity of the polarized radiation and the apparent direction of its linear polarization. The computational framework adopted in this investigation is based on the methodology established in Refs. ~\cite{Delijski:2023},\cite{Nedkova:2023}. Therefore, we outline only the essential elements of the formalism relevant to our study.

Taking advantage of the static character and spherical symmetry of the underlying spacetime, we define a local orthonormal basis consisting of the following tetrad vectors
\begin{equation}\label{eq:tetrad}
e_{(t)}=(-g_{tt})^{-1/2}\partial_t,\qquad
e_{(r)}=g_{rr}^{-1/2}\partial_r,\qquad
e_{(\theta)}=\frac{1}{r}\partial_\theta,\qquad
e_{(\phi)}=\frac{1}{r\sin\theta}\partial_\phi .
\end{equation}
The orientation of the radial tetrad vector is selected along the direction of increasing radial coordinate. Projecting the photon four-momentum onto this basis allows us to express its components as registered by a local static observer. For the class of metrics investigated in this work, the resulting expressions take the form
\begin{equation}\label{tetrad_momenta}
p^{(t)}=\frac{E}{\sqrt{-g_{tt}}},
\qquad
p^{(r)}=\frac{p_r}{\sqrt{g_{rr}}},
\qquad
p^{(\theta)}=\frac{p_\theta}{r},
\qquad
p^{(\phi)}=\frac{L}{r\sin\theta},
\end{equation}
with $E=-p_t$ and $L=p_\phi$ representing the conserved energy and azimuthal angular momentum of the photon.

We describe the kinematic properties of the radiating plasma by introducing a three-velocity vector lying entirely within the equatorial plane
\begin{equation}\label{eq:betaboost}
\vec{\beta}
=
\beta\left(
\cos\chi\,e_{(r)}
+\sin\chi\,e_{(\phi)}
\right),
\end{equation}
where the dimensionless parameter $\beta$ specifies the magnitude of the fluid velocity relative to the speed of light, and the angular variable $\chi$ characterizes its direction in the equatorial plane. Within the adopted phenomenological description, the plasma velocity is prescribed independently and is not necessarily restricted to the motion of particles following circular timelike geodesics.

The physical quantities associated with the emission process are conveniently evaluated in a reference frame co-moving with the plasma. This frame is constructed from the static orthonormal tetrad \eqref{eq:tetrad} by performing a Lorentz transformation associated with the fluid velocity $\vec{\beta}$. Adopting the ordering $(t,r,\phi,\theta)$ for the tetrad components, we obtain the expressions
\begin{equation}\label{eq:lorentz_boost}
\hat e_{(a)}^{\,\mu}
=
\Lambda_{(a)}^{\;\;\;\,(b)}e_{(b)}^{\,\mu},
\end{equation}
where the Lorentz transformation matrix is given by

\begin{equation}\label{eq:lorentz_matrix}
\begin{gathered}
\Lambda
=
\begin{pmatrix}
\gamma
&
-\beta\gamma\cos\chi
&
-\beta\gamma\sin\chi
&
0
\\[1mm]
-\beta\gamma\cos\chi
&
1+(\gamma-1)\cos^2\chi
&
(\gamma-1)\sin\chi\cos\chi
&
0
\\[1mm]
-\beta\gamma\sin\chi
&
(\gamma-1)\sin\chi\cos\chi
&
1+(\gamma-1)\sin^2\chi
&
0
\\[1mm]
0&0&0&1
\end{pmatrix},
\\[2mm]
\gamma=(1-\beta^2)^{-1/2}.
\end{gathered}
\end{equation}
In the following analysis, we use a hat to distinguish the components of physical quantities evaluated in the plasma rest frame.

In this reference frame, we characterize the magnetic field permeating the emitting region and the spatial momentum of the radiated photon by the vectors

\begin{equation}
\vec{B}=(\hat{B}^{r},\hat{B}^{\phi},\hat{B}^{\theta}),
\end{equation}

and
\begin{equation}
\vec{p}=(\hat{p}^{r},\hat{p}^{\phi},\hat{p}^{\theta}).
\end{equation}

The linear polarization generated through the synchrotron mechanism is oriented perpendicular to the plane spanned by the magnetic field and the photon three-momentum. Accordingly, its spatial representation can be constructed as

\begin{equation}\label{eq:polcross}
\vec{f}
=
\frac{\vec{p}\times\vec{B}}{|\vec{p}|}.
\end{equation}
In the reference frame attached to the emitting fluid, the time component of the polarization four-vector is zero. Its norm is determined by the magnetic field strength and the relative orientation of the magnetic field and the photon momentum according to

\begin{equation}
\hat{f}^{a}\hat{f}_{a}
=
\sin^2\zeta\,|\vec{B}|^2,
\qquad
\sin\zeta
=
\frac{|\vec{p}\times\vec{B}|}
{|\vec{p}||\vec{B}|},
\end{equation}
where $\zeta$ corresponds to the synchrotron pitch angle.

The reconstruction of the polarization state registered at large distances requires determining the evolution of the polarization four-vector during photon propagation through the curved spacetime. The photon momentum follows the null-geodesic equation, while the polarization vector is transported parallel to itself and preserves its orthogonality to the photon four-momentum. These conditions are expressed as
\begin{equation}
p^\mu\nabla_\mu p^\nu=0,
\qquad
p^\mu\nabla_\mu f^\nu=0,
\qquad
p_\mu f^\mu=0.
\end{equation}

The static and spherically symmetric geometries investigated in this work possess hidden symmetries which enable the replacement of the differential equations governing polarization transport with algebraic relations. This construction relies on the existence of an antisymmetric rank-two Killing–Yano tensor. For the considered family of metrics satisfying \(g_{tt}g_{rr}=-1\), the tensor is characterized by a single independent nonzero component

\begin{equation}\label{eq:KY_tensor}
Y_{\theta\phi}
=
-Y_{\phi\theta}
=
r^3\sin\theta .
\end{equation}
By applying the Hodge dual operation
$\widetilde{Y}_{\mu\nu}
=\frac{1}{2}\epsilon_{\mu\nu\alpha\beta}Y^{\alpha\beta}$,
we obtain an associated conformal Killing–Yano tensor whose nonzero components are specified by
\begin{equation}\label{eq:CKY_tensor}
\widetilde{Y}_{tr}
=
-\widetilde{Y}_{rt}
=
r .
\end{equation}
The contraction of these tensors with the photon momentum and polarization four-vector yields a pair of integrals of motion
\begin{equation}\label{kappa_def}
\kappa_1
=
\widetilde{Y}_{\mu\nu}p^\mu f^\nu,
\qquad
\kappa_2
=
Y_{\mu\nu}p^\mu f^\nu ,
\end{equation}
which are preserved during photon propagation. Substituting the explicit components of the Killing–Yano tensor and its dual, we obtain the following expressions applicable to the regular geometries under consideration
\begin{equation}\label{kappa_12}
\begin{aligned}
\kappa_1
&=
r\left(p^t f^r-p^r f^t\right),
\qquad
\kappa_2
&=
r^3\sin\theta
\left(p^\theta f^\phi-p^\phi f^\theta\right).
\end{aligned}
\end{equation}
The invariance of these quantities along the photon trajectory makes it possible to establish a direct correspondence between the polarization properties at the source and those accessible to a distant observer. For the purposes of the numerical simulations, we determine $\kappa_1$ and $\kappa_2$ at the location of the emitting fluid by transforming the locally defined photon momentum and polarization vector using Eqs. \eqref{eq:lorentz_boost}-\eqref{eq:lorentz_matrix}. Their values are subsequently retained along the entire photon path. Consequently, the observable polarization can be reconstructed without explicitly solving the differential equations describing the parallel transport of the polarization vector.

To describe the apparent propagation direction of the radiation arriving at an observer situated at $(r_0,\theta_0)$, we introduce two celestial angles, $\tilde{\alpha}$ and $\tilde{\beta}$. These angular variables are defined with respect to the local orthonormal basis \eqref{eq:tetrad} through the ratios of the locally measured photon momentum components

\begin{equation}\label{obs_angles}
\sin\tilde{\alpha}
=
\frac{p^{(\theta)}}{p^{(t)}},
\qquad
\tan\tilde{\beta}
=
\frac{p^{(\phi)}}{p^{(r)}}.
\end{equation}
The apparent position of the photon on the observer's sky can then be specified by the Cartesian celestial coordinates
\begin{equation}\label{obs_coord}
\begin{aligned}
x
&=
-r_0\tan\tilde{\beta}
=
-r_0\,\frac{p^{(\phi)}}{p^{(r)}}
\simeq
-\frac{p_\phi}{E\sin\theta_0}
=
-\frac{L}{E\sin\theta_0},
\\[2mm]
y
&=
r_0\sin\tilde{\alpha}
=
r_0\,\frac{p^{(\theta)}}{p^{(t)}}
\simeq
\frac{p_\theta}{E}.
\end{aligned}
\end{equation}

The limiting relations in Eq. ($\ref{obs_coord}$) follow from the asymptotic properties of the spacetime and the null character of the photon trajectories. In particular, asymptotic flatness implies that $p^{(t)}\rightarrow E$, whereas photons reaching the distant observer along outward-directed trajectories satisfy $p^{(r)}\rightarrow E$. The latter condition is compatible with the choice of orientation of the radial tetrad vector in Eq. \eqref{eq:tetrad}. In this manner, the angular variables $\tilde{\alpha}$ and $\tilde{\beta}$, which characterize the photon direction in the local observer frame, are mapped onto the Cartesian coordinates $(x,y)$ identifying the corresponding point on the celestial image.

Once the apparent position of the photon has been established, the projection of its polarization vector onto the observer's screen can be recovered by employing the two conserved quantities introduced in Eq. ($\ref{kappa_12}$). The horizontal and vertical components of the projected vector are expressed as

\begin{equation}\label{obs_polarization_unnorm}
\begin{aligned}
f^x
&=
\frac{x\kappa_1+y\kappa_2}{x^2+y^2},
\\[1mm]
f^y
&=
\frac{y\kappa_1-x\kappa_2}{x^2+y^2}.
\end{aligned}
\end{equation}
For convenience, we introduce a unit polarization vector on the image plane normalizing its components as
\begin{equation}\label{obs_polarization}
\begin{aligned}
f^x_{\rm obs}
&=
\frac{x\kappa_1+y\kappa_2}
{\sqrt{(\kappa_1^2+\kappa_2^2)(x^2+y^2)}},
\\[2mm]
f^y_{\rm obs}
&=
\frac{y\kappa_1-x\kappa_2}
{\sqrt{(\kappa_1^2+\kappa_2^2)(x^2+y^2)}}.
\end{aligned}
\end{equation}

The combination of Eqs. ~\eqref{kappa_12} and \eqref{obs_polarization} thus enables us to infer the apparent alignment of the polarization vector on the observer's sky directly from the physical conditions prevailing at the emission point.

The intensity of the synchrotron radiation reaching the observer is influenced by several factors, including the orientation of the photon momentum relative to the magnetic field, the frequency of the radiation, and the distance covered by the photon inside the radiating plasma \cite{Narayan:2021}. Within the adopted model, the latter contribution is accounted for by introducing an effective propagation length

\begin{equation}\label{eq:path_length}
l_p
=
\frac{\hat p^{(t)}}{\hat p^{(\theta)}}\,H,
\end{equation}
where $H$ is the vertical thickness of the thin emitting layer. The quantities $\hat{p}^{(t)}$ and $\hat{p}^{(\theta)}$ correspond to the components of the photon four-momentum evaluated in the rest frame of the emitting fluid. Eq. ($\ref{eq:path_length}$) approximates the distance traveled by the radiation through the plasma under the assumptions that the emission region is geometrically thin and optically transparent \cite{Narayan:2021}.

Another essential ingredient in the evaluation of the observed intensity is the modification of the photon frequency between the emission and observation points. While the energy registered by an asymptotic observer is given by the conserved quantity $E$, the photon energy measured in the plasma rest frame corresponds to $\hat{p}^{(t)}$. Their ratio determines the frequency-shift factor

\begin{equation}\label{eq:doppler_factor}
\delta
=
\frac{\nu_{\rm obs}}{\nu_{\rm em}}
=
\frac{E}{\hat p^{(t)}} .
\end{equation}

The synchrotron intensity is modified by the Doppler weighting $\delta^{3+\alpha_\nu}$ with $\alpha_\nu$ denoting the spectral index of the radiation. Taking into account this contribution together with the dependence on the synchrotron pitch angle and the effective path length through the emitting region, the magnitude of the observed polarized intensity is determined by \cite{Narayan:2021}

\begin{equation}\label{eq:polarized_intensity}
|I|
=
\delta^{3+\alpha_\nu}\,
l_p\,
(\sin\zeta)^{1+\alpha_\nu}.
\end{equation}

In the following analysis, we set the spectral index to $\alpha_\nu=1$, in accordance with the phenomenological synchrotron emission models previously employed in the interpretation of the polarized radiation from M87* \cite{Narayan:2021,Gelles:2021}.

For this particular choice of the spectral index, the electric field components describing the observed linearly polarized radiation can be written as

\begin{equation}\label{pol_EVPA}
\begin{aligned}
E^x_{\rm obs}
&=
\delta^2\,l_p^{1/2}\,\sin\zeta\,f^x_{\rm obs},
\\[2mm]
E^y_{\rm obs}
&=
\delta^2\,l_p^{1/2}\,\sin\zeta\,f^y_{\rm obs},
\\[2mm]
|I|
&=
(E^x_{\rm obs})^2+(E^y_{\rm obs})^2.
\end{aligned}
\end{equation}

In addition to the distribution of the polarized intensity, we investigate the spatial variation of the apparent polarization direction across the image of the emitting ring. This property is quantified by the electric vector position angle (EVPA). Following the angular convention adopted in the present work, the EVPA is evaluated counterclockwise with respect to the positive horizontal axis of the observer's screen and is expressed through the components of the normalized polarization vector as

\begin{equation}\label{eq:EVPA}
{\rm EVPA}
=
\arctan\left(-\frac{f^x_{\rm obs}}{f^y_{\rm obs}}\right).
\end{equation}

Due to the intrinsic symmetry of linear polarization, two orientations separated by an angle of $\pi$ correspond to physically indistinguishable polarization states. Accordingly, the EVPA is determined only up to integer multiples of $\pi$. For the numerical representation of this observable, we consistently employ the angular branch specified by Eq. ($\ref{eq:EVPA}$). Therefore, discontinuities in the EVPA profiles should be interpreted carefully, since abrupt variations originating from the choice of angular branch do not necessarily indicate an actual change in the physical orientation of the polarized radiation.

\section{Morphology of the images of the circular orbits}

The investigation of the observable polarization associated with synchrotron radiation from a thin equatorial fluid ring requires knowledge of its apparent shape and the distribution of the polarization vector along its image. We begin by examining how circular equatorial orbits are mapped onto the image plane of a distant observer. The symmetries of static and spherically symmetric spacetimes enable us to address this problem within a semi-analytical framework, facilitating the interpretation of the resulting image configurations and the identification of distinctive observational features. The adopted approach relies on the integral representation of the equations governing photon motion, supplemented by a numerical reconstruction of the null geodesics connecting the emission region to the observer. The formalism is extensively developed in Refs. \cite{Delijski:2023}-\cite{Nedkova:2023} and discussed in our related work \cite{Angelov:2026}. Therefore, we outline in the following only the aspects relevant to our investigation.

Let us introduce a static and spherically symmetric line element of the form

\begin{equation}
ds^2=-A_1(r)\,dt^2+A_2(r)\,dr^2
+r^2\left(d\theta^2+\sin^2\theta\,d\phi^2\right),
\end{equation}
with the metric functions satisfying $A_1(r)=1/A_2(r)$ for the class of solutions under consideration. The propagation of light in the gravitational field of the compact object governs the apparent structure of the equatorial emitting ring. The magnitude of the angular deflection experienced by the photons, together with the occurrence of turning points in their radial motion, controls the multiplicity, position, and shape of the images accessible to a distant observer.

As a consequence of the spherical symmetry of the geometry, photon motion takes place within a fixed orbital plane. Introducing the impact parameter $b=J/E$, we express the angular displacement accumulated along the photon trajectory in the integral form

\begin{equation}\label{phi:1}
\Delta\phi(b) = \int
\frac{dr}
{r^2\sqrt{\frac{1}{b^2}
-\frac{A_1}{r^2}}}.
\end{equation}
The quantity $J$ represents the conserved total angular momentum of the photon. At sufficiently large radial distances, where the geometry approaches flat spacetime, the impact parameter can be identified with the radial coordinate on the observer's image plane, $b=\sqrt{x^2+y^2}$. The physical configuration adopted throughout the analysis consists of a circular source confined to the equatorial plane at a radial distance $r=r_{\mathrm{source}}$ and an observer situated at $r=r_{\mathrm{obs}}$.

The apparent location of an incoming photon on the observer's sky can be specified in terms of the angular variables $\tilde{\alpha}$ and $\tilde{\beta}$ defined in Eq. $(\ref{obs_angles})$. Introducing the locally measured photon energy
\begin{eqnarray}
E_{\mathrm{obs}}=p^{(t)}
=\frac{E}{\sqrt{-g_{tt}(r_{\mathrm{obs}})}},
\end{eqnarray}
we obtain the following representation of the covariant spatial components of its four-momentum
\begin{eqnarray}\label{p_alpha}
&&p_\theta=\mathcal{E}_{\rm obs}\sqrt{g_{\theta\theta}}\,\sin\tilde{\alpha},
\qquad
p_\phi=\mathcal{E}_{\rm obs}\sqrt{g_{\phi\phi}}\,
\sin\tilde{\beta}\,\cos\tilde{\alpha},
\nonumber\\[2mm]
&&p_r=\mathcal{E}_{\rm obs}\sqrt{g_{rr}}\,
\cos\tilde{\beta}\,\cos\tilde{\alpha},
\end{eqnarray}
The metric functions entering these expressions are taken at the observation point. Since the spatial path followed by a photon with a prescribed initial direction is independent of its energy normalization, the reconstruction of the images can be performed by choosing $E_{\mathrm{obs}}=1$. Eqs. ($\ref{obs_coord}$) and ($\ref{p_alpha}$) thus establish the correspondence between the momentum of the incoming photon in the observer's local frame and its celestial coordinates.

An alternative parameterization of the photon direction can be introduced through the angular variables $\eta$ and $\xi$, defined with respect to the orthonormal tetrad ($\ref{eq:tetrad}$), the former describes the inclination of the plane containing the photon trajectory relative to the azimuthal direction, while the latter characterizes the angular deviation of the photon direction from the radial direction pointing toward the central object. For an observer situated in the asymptotically flat region, the transformation between the two angular parameterizations reads
\begin{equation}\label{phi:celecele}
\tilde{\alpha}=\xi\cos\eta,
\qquad
\tilde{\beta}=\xi\sin\eta.
\end{equation}
The geometrical constraints imposed by spherical symmetry enable us to express the azimuthal position of the emission point in terms of the celestial coordinate $\eta$ and the inclination $i$ of the observer. According to the angular convention employed in our analysis, we have
\begin{equation}\label{phi:2}
\phi
=
\arccos
\left(-
\frac{\sin\eta\,\tan i}
{\sqrt{1+\sin^2\eta\,\tan^2 i}}
\right).
\end{equation}
The combination of the integral representation of the photon motion \eqref{phi:1} with the geometrical relation \eqref{phi:2} establishes an implicit correspondence between the impact parameter and the celestial angle $\eta$. For photons traveling from the emission radius $r_{\mathrm{source}}$ to the observation point $(r_{\mathrm{obs}},i)$ along trajectories characterized by monotonic radial motion, this correspondence is expressed as
\begin{equation}\label{orbit:1}
\int_{r_{\rm source}}^{r_{\rm obs}}
\frac{dr}
{r^2\sqrt{\frac{1}{b^2}
-\frac{A_1}{r^2}}}
=
\arccos
\left(-
\frac{\sin\eta\,\tan i}
{\sqrt{1+\sin^2\eta\,\tan^2 i}}
\right).
\end{equation}
The gravitational field of the compact object may induce sufficiently large angular deflections for photons to wind around the central body before arriving at the observation point. Such trajectories account for the appearance of images belonging to higher lensing orders. Their contribution is incorporated by generalizing Eq. ($\ref{orbit:1}$) to

\begin{equation}\label{orbit:2}
\int_{r_{\rm source}}^{r_{\rm obs}}
\frac{dr}
{r^2\sqrt{\frac{1}{b^2}
-\frac{A_1}{r^2}}}
=
k\pi
+
\arccos
\left(-
\frac{\sin\eta\,\tan i}
{\sqrt{1+\sin^2\eta\,\tan^2 i}}
\right),
\end{equation}
where the integer $k$ serves to distinguish the different orders of the gravitationally lensed images. Within the adopted classification scheme the image order $k$ is related to the angular displacement accumulated along the photon trajectory as $\Delta\phi \in = [k\pi,(k + 1)\pi],\, k\in \mathbb{N}$.

\begin{figure}[t!]
    \centering
    \includegraphics[width=13.1cm]{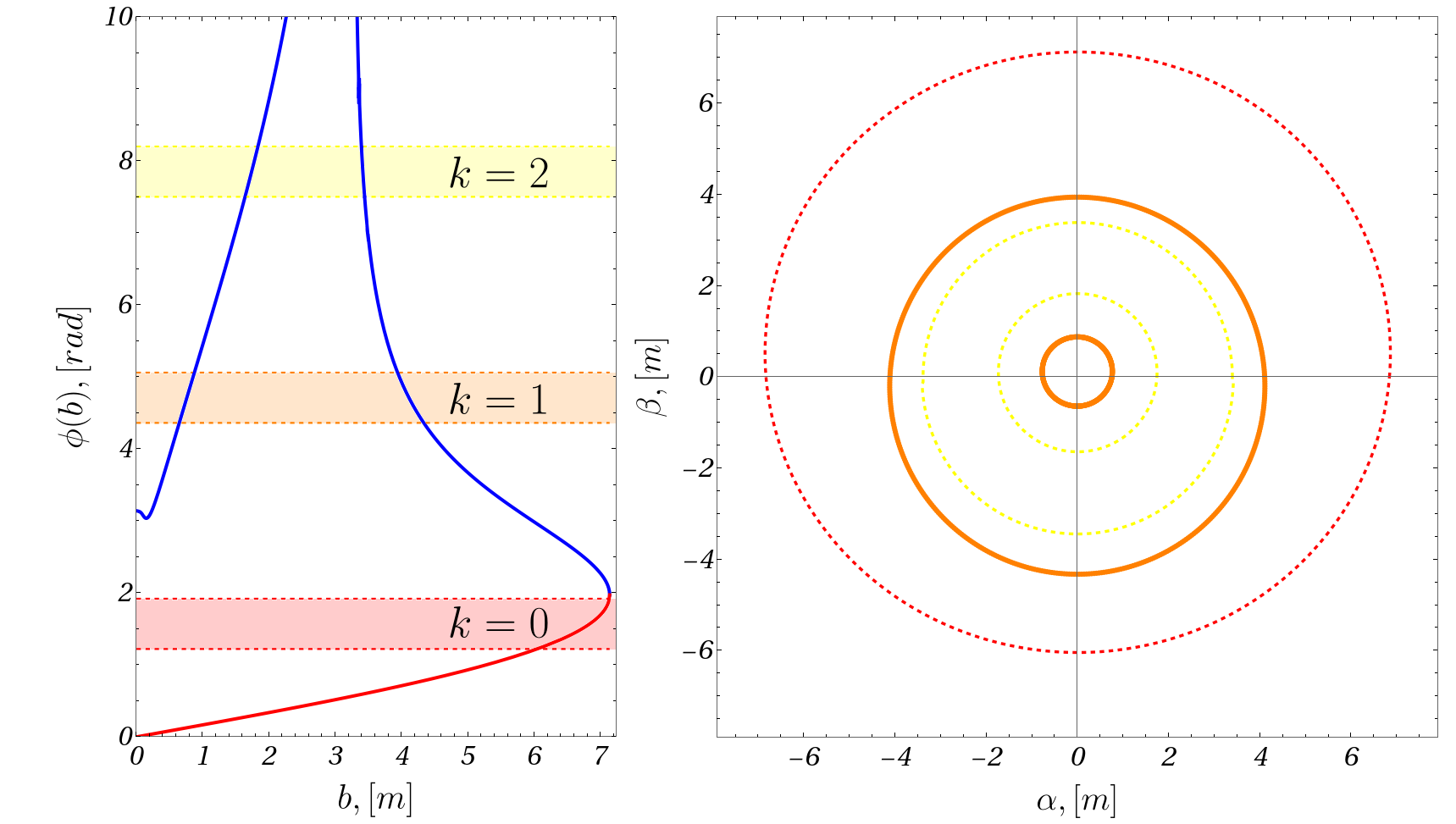}
    \caption{Image formation for ultra-compact particle-like geometries in the Simpson spacetime. We present the deflection curve (left) and the corresponding images of an emitting ring located at $r_{source} = 6m$ (right). We observe a direct image ($k=0$) in red, two indirect images of order $k=1$ in orange, and two indirect images of order $k=2$ in yellow. An infinite hierarchy of higher order images ($k \geq 3$) exists which are not included in the figure. The regularization parameter is $\ell = 0.78$. The observer is located at $r_{obs} = 10^4m$ with inclination $i=20^\circ$.
    }
    \label{fig:images1}
\end{figure}

\begin{figure}[t!]
    \centering
    \includegraphics[width=13.1cm]{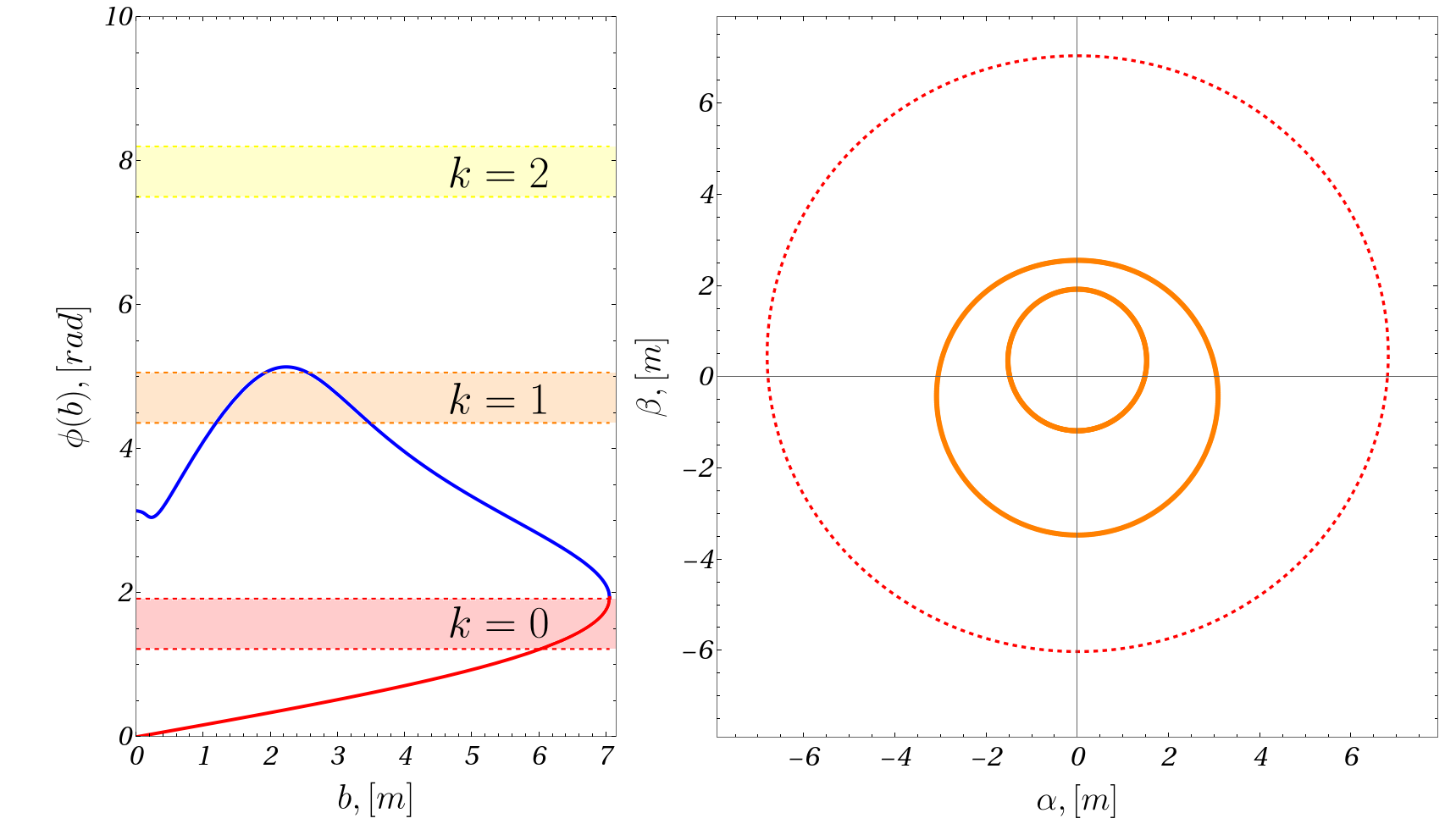} \\
    a)   \\
   \includegraphics[width=13.1cm]{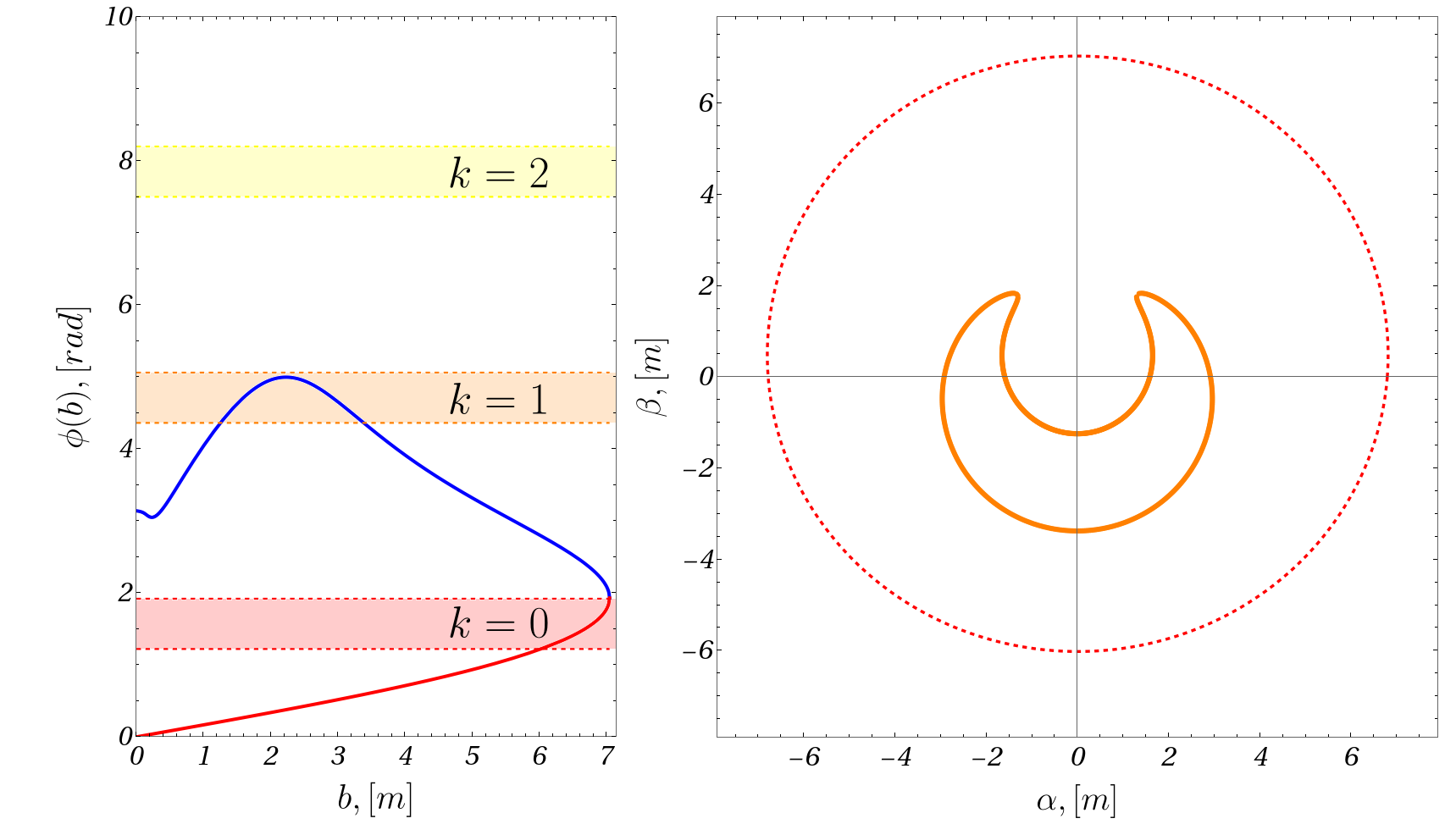} \\
   b)
    \caption {Image formation for particle-like geometries with no photon spheres in the Simpson spacetime. We present the deflection curve (left) and the corresponding images of an emitting ring located at $r_{source} = 6m$ (right). We observe a direct image ($k=0$) in red, and indirect images of order $k=1$ in orange. Two types of geometry of the indirect images are possible depending on the location of the maximum of the deflection curve: a) two disconnected circular images, and b) a simply connected crescent-like image. The regularization parameter are a) $\ell = 1.15$, and b) $\ell = 1.18$. The observer is located at $r_{obs} = 10^4m$ with inclination $i=20^\circ$.
    }
    \label{fig:images2}
\end{figure}

Two qualitatively different types of photon motion should be taken into account when reconstructing the observable images. In addition to photons moving monotonically toward the observer, one must consider trajectories along which the radial coordinate attains a minimum. Photons belonging to the second category are initially directed toward the central region of the spacetime. After reaching their closest approach at $r=r_0$, they reverse their radial motion and propagate outward until they reach the observer. The total angular displacement is consequently obtained by adding the individual contributions accumulated along the inward and outward portions of the trajectory
\begin{equation}\label{orbit:11}
\int_{r_0}^{r_{\rm source}}
\frac{dr}
{r^2\sqrt{\frac{1}{b^2}
-\frac{A_1}{r^2}}}
+
\int_{r_0}^{r_{\rm obs}}
\frac{dr}
{r^2\sqrt{\frac{1}{b^2}
-\frac{A_1}{r^2}}}
=
k\pi
+
\arccos
\left(-
\frac{\sin\eta\,\tan i}
{\sqrt{1+\sin^2\eta\,\tan^2 i}}
\right).
\end{equation}
The condition of vanishing radial momentum at the point of closest approach provides a direct relation between $r_0$ and the impact parameter of the photon,
\begin{equation}\label{eq:b9}
b=\frac{r_0}{\sqrt{A_1(r_0)}}.
\end{equation}
The boundary between the two types of radial motion is attained when the point of closest approach tends to the radial position of the emitting ring, $r_0\rightarrow r_{\mathrm{source}}$. Substituting this condition into Eq. ($\ref{eq:b9}$), we obtain the limiting impact parameter

\begin{equation}\label{eq:b10}
b_{\rm lim}
=
\frac{r_{\rm source}}
{\sqrt{A_1(r_{\rm source})}}.
\end{equation}
For a prescribed inclination $i$, varying the celestial coordinate $\eta$ in Eq. ($\ref{orbit:2}$) determines the range of angular deflections compatible with the observation of an image of order $k$. The corresponding observational interval has a width given by
\begin{eqnarray}
\Delta\varphi^{(k)}
=\varphi_{\max}^{k}-\varphi_{\min}^{k}.
\end{eqnarray}
The qualitative properties of the lensed images can be inferred by examining the deflection function $\varphi(b)$ in relation to the angular domains associated with the individual image orders. This approach is illustrated in Figs. \ref{fig:images1}-\ref{fig:images2}, where the observational intervals are superimposed on the deflection curves. The portions of the deflection function contained within a particular angular domain select the photon trajectories responsible for the formation of the respective image. To distinguish between the two categories of radial motion, we use blue lines for photons that experience a radial turning point and red lines for those whose radial coordinate varies monotonically.

An important advantage of this representation is that the geometrical characteristics of the images can be deduced directly from the structure of the deflection function. The number of intersections between its individual branches and the observational domains depends both on the parameters specifying the spacetime and on the geometrical arrangement of the emitting ring and the observer. Whenever the angular domain associated with a particular lensing order overlaps two mutually separated segments of the deflection function, the corresponding image separates into two distinct components on the celestial plane. The resulting components are spatially separated on the observer's image plane. A different configuration arises when the angular deflections covered by a given branch constitute only a subset of the observational interval. Under these circumstances, the corresponding image component extends over a restricted range of celestial directions and does not form a closed contour enclosing the center of the image plane.

In the regular black hole regime, the deflection curve exhibits the same qualitative behavior as in the Schwarzschild spacetime, resulting in an analogous image structure. This behavior was discussed in our previous work \cite{Angelov:2026}. For each image order $k$, the observational interval $\Delta\varphi^{(k)}$ intersects the deflection curve over a single connected range of impact parameters. Consequently, only one image component is formed for each image order.

A considerably richer image structure emerges in the case of regular particle-like geometries. The corresponding deflection curves possess two branches associated with photon trajectories undergoing a radial turning point. For ultracompact particle-like solutions, these branches approach asymptotically the critical impact parameter associated with the unstable photon sphere from above and below, respectively. (see Fig. \ref{fig:images1}). The intersection of the deflection branches with the observational intervals $\Delta\phi^{(k)}$ selects two disjoint domains of impact parameters. Consequently, each image order $k\geq 1$ comprises two spatially separated image components on the observer's sky. In contrast, for particle-like configurations admitting no light rings, the branches join smoothly giving rise to a global maximum of the deflection curve. If the maximum lies above the observational interval associated with the highest attainable image order $k_{max}$, we obtain two spatially disconnected image components on the observer's sky of order $1\leq k\leq k_{max}$ (see Fig. \ref{fig:images2}a). On the other hand, if the maximum lies within the observational interval for $k_{max}$, we obtain two spatially disconnected images of order $1\leq k < k_{max}$. The image of the highest order $k_{max}$ does not close around the coordinate origin on the observer's sky and possesses a crescent-like shape (see Fig. \ref{fig:images2}b). In this classification we don't include the direct images of order $k=0$. Their morphology is determined by more involved considerations which were studied in detail in our previous work \cite{Angelov:2026}.

In this work we are interested in investigating the indirect images of the lowest order $k=1$ for regular particle-like geometries. The different types of deflection curves which can occur in these geometries are illustrated in Figs. \ref{fig:images1}-\ref{fig:images2} showing the Simpson spacetime as a representative example. We see that in the ultra-compact geometries the circular orbits always possess two disconnected images of order $k=1$ on the observer's sky. In spacetimes with no light rings we observe two disconnected images of order $k=1$ when the maximum of the deflection curve lies above the observation interval $\Delta\phi^{(k=1)}$. In the cases where the maximum of the deflection curve is located within the observation interval $\Delta\phi^{(k=1)}$ the indirect image of order $k=1$ forms a crescent which does not encompass the coordinate origin. Furthermore, if the maximum of the deflection curve lies below the observation interval $\Delta\phi^{(k=1)}$ no indirect image of order $k=1$ is observed. The occurrence of these scenarios depends on several parameters which include the emitting radius, the observer's inclination and the regularization parameter of the spacetime.

\begin{figure}[t!]
    \centering
    \includegraphics[width=12.1cm]{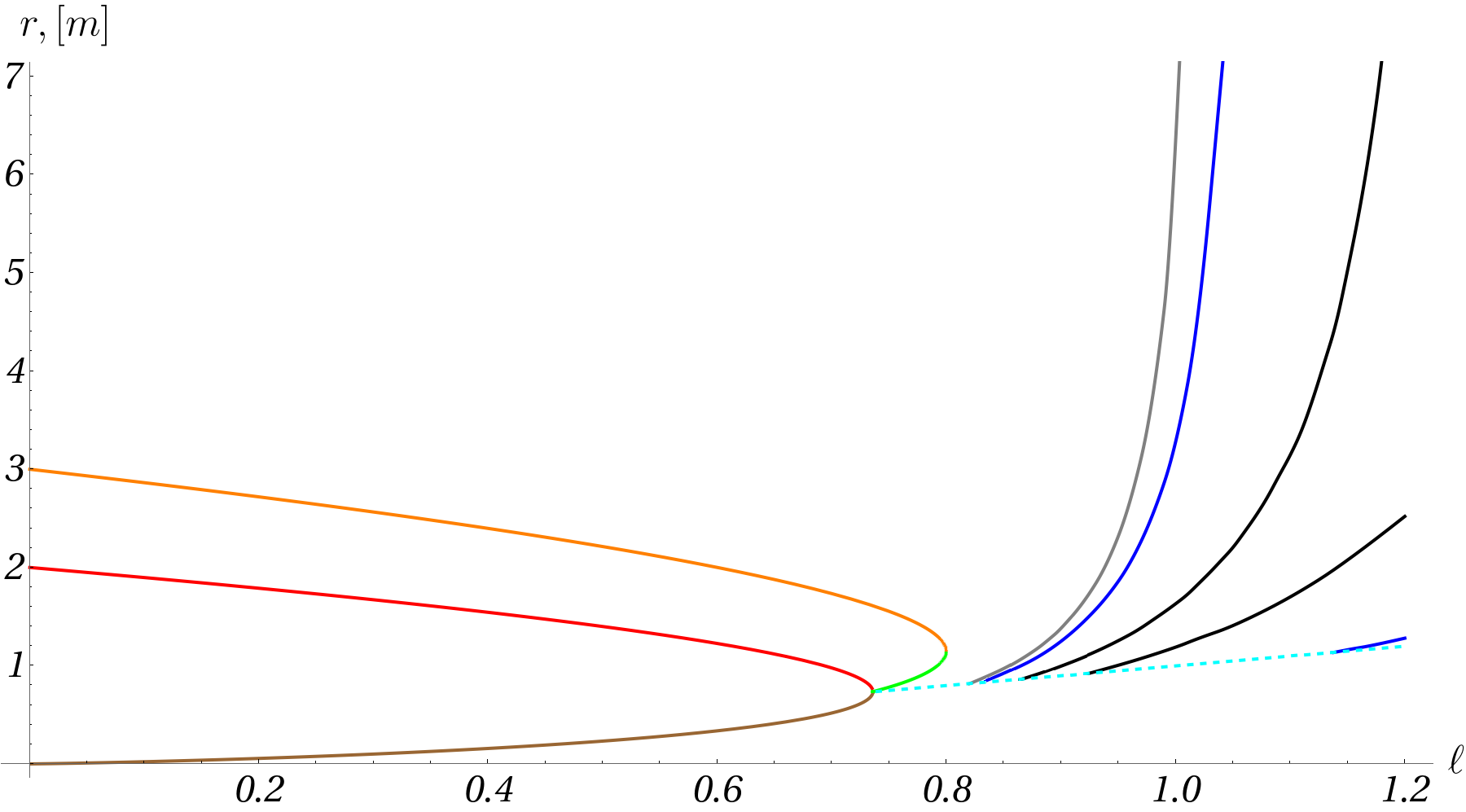} \\
    a)    \\
   \includegraphics[width=12.1cm]{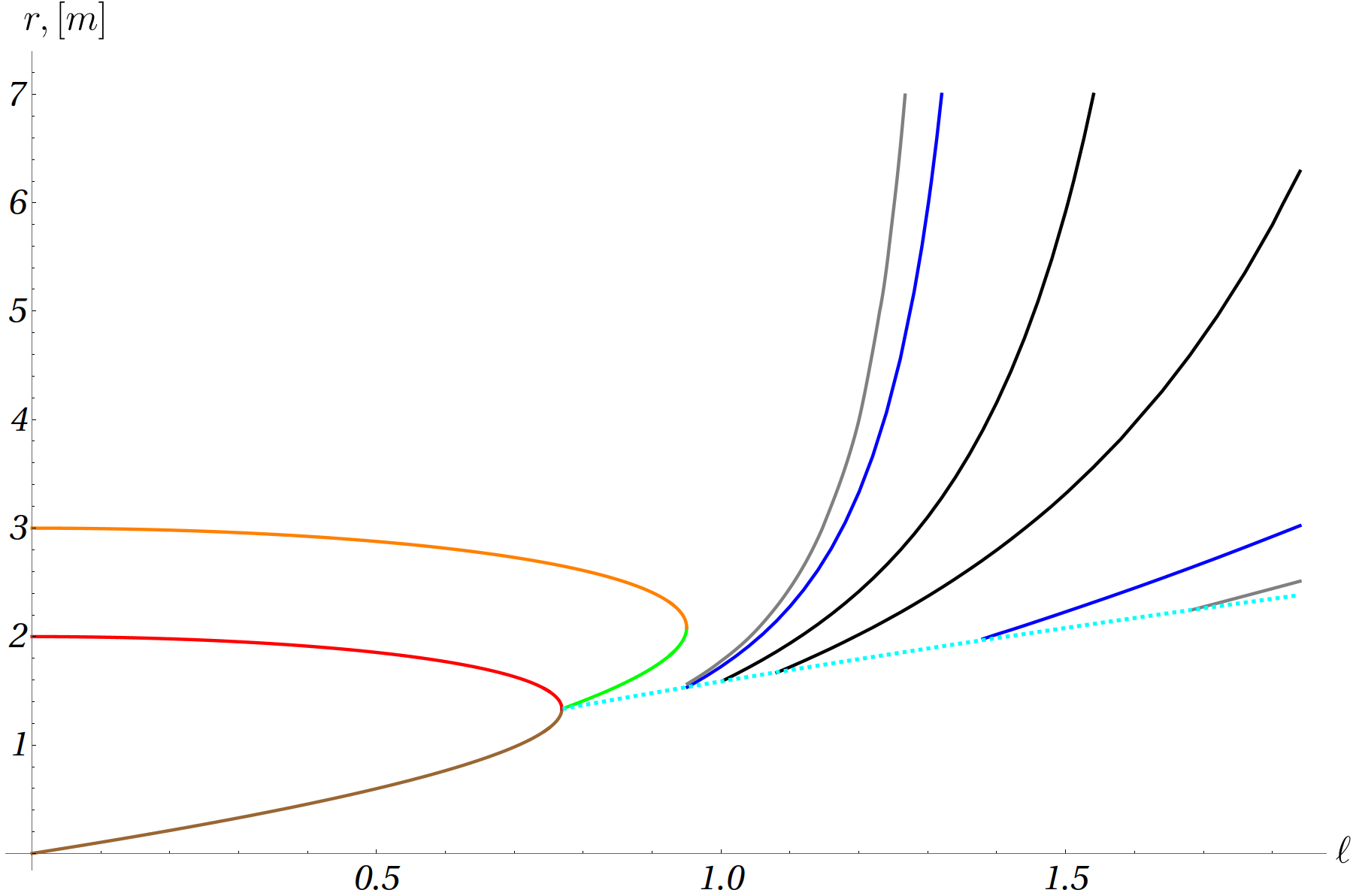} \\
   b)
    \caption{Parameter space for the formation of indirect images of order $k=1$ with different morphology for particle-like solutions with no photon spheres a) in the Simpson spacetime, and b) in the Hayward spacetime. Depending on the regularization parameter $\ell$, the emitting radius $r$, and the observer's inclination we may observe two disconnected circular images, a simply connected crescent-like image, or no images. We present the curves which mark the transition between these regimes for three inclinations of the observer: $i=89.9^{\circ}$ (grey lines), $i=70^{\circ}$ (blue lines) and  $i=20^{\circ}$ (black lines). In each case we have two disconnected images at the leftmost region, crescent-like image in the region between the two curves and no image in the rightmost region. The location of the Killing horizons is depicted in brown and red, while the photon spheres are shown in green and orange. The cyan curve represents the location of the innermost circular orbit.
    }
    \label{fig:image_type}
\end{figure}

In Fig. $\ref{fig:image_type}$ we study numerically the parametric space for the formation of the different types of images of order $k=1$ in the Hayward and Simpson particle-like geometries with no photon spheres. Considering a fixed inclination angle of the observer we explore the values of the regularization parameter $\ell$ and the emitting radius $r$ for which we observe two disconnected circular images, a simply connected crescent-like image, or no images of order $k=1$ depicting the boundaries between these regimes by a solid curve. For example, for the observer's inclination $i=20^{\circ}$ two disconnected images are observed in the region prior to the left black curve, crescent-like images are observed in the region between the two black curves and after passing the right black curve images of order $k=1$ can no longer be observed. We investigate the parametric space for several inclination angles showing that higher inclinations allow for broader regions with crescent-like images. Furthermore, when the inclination increases the threshold for observing indirect images moves towards higher values of the regularization parameter and lower emitting radii close to the ICO limit. Thus, the indirect images become observable for a broader class of geometries.

\section{Comparison of the outer indirect image
with its Schwarzschild counterpart}

To assess how the spacetime geometry affects the apparent position and polarization of the outer indirect image ($k=1$), we compare this image in the Hayward and Simpson spacetimes with its Schwarzschild counterpart. In our previous study of direct images of order $k=0$ \cite{Angelov:2026}, we fixed the emission radius in the Schwarzschild spacetime and adjusted it in each regular geometry so that the images appeared at the same position on the observer's sky. For first-order images, however, our numerical results indicate that an emitting ring in the regular spacetimes would have to lie at $r_{source}>400m$ for its outer image to match the apparent position of the Schwarzschild image of a ring at $r_{source}=6m$. We therefore adopt a common emission radius for the three spacetimes.

\begin{figure}[h]
    \centering
    \includegraphics[width=15.2cm]{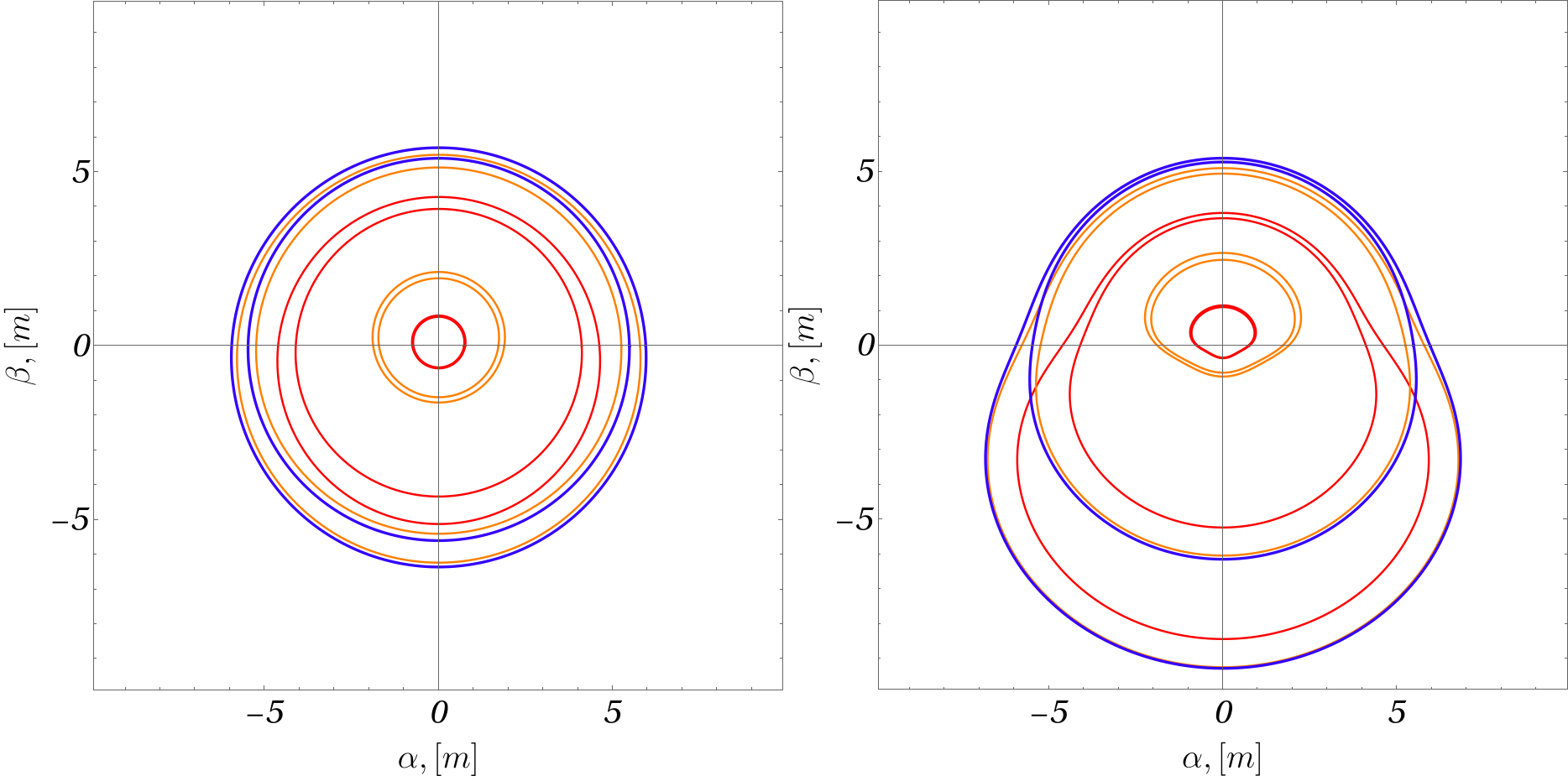}
    \caption{First-order images of equatorial emitting rings on the observer's sky in the Schwarzschild spacetime (blue), the Hayward spacetime (orange) and the Simpson spacetime (red) for inclinations $i=20^{\circ}$ (left) and $i=70^{\circ}$ right). Each panel shows the images for both emission radii, $r_{source}=6m$ and $r_{source}=30m$. The observer is located at $r_{obs}=10^4m$. In the Simpson spacetime $\ell=0.78$ while in the Hayward spacetime $\ell=0.92$}
    \label{fig:imagesizecomparisonSHS1}
\end{figure}

Fig.~\ref{fig:imagesizecomparisonSHS1} shows the apparent positions of the images for two emission radii, $r_{source}=6m$ and $30m$, and two observer inclinations, $i=20^{\circ}$ and $70^{\circ}$. In each of the configurations shown, the outer image is smaller in the Hayward spacetime than in the Schwarzschild spacetime and smaller still
in the Simpson spacetime.

We now fix $r_{source}=6m$ and examine whether the differences in image position are accompanied by differences in polarized intensity or EVPA. The inner first-order image in the
regular spacetimes has no Schwarzschild counterpart. For the comparison of the outer images, we select magnetic field configurations and plasma velocity directions for which the outer
image is brighter than the inner one.

\begin{figure}[h!]
    \centering
    \includegraphics[width=15.2cm]{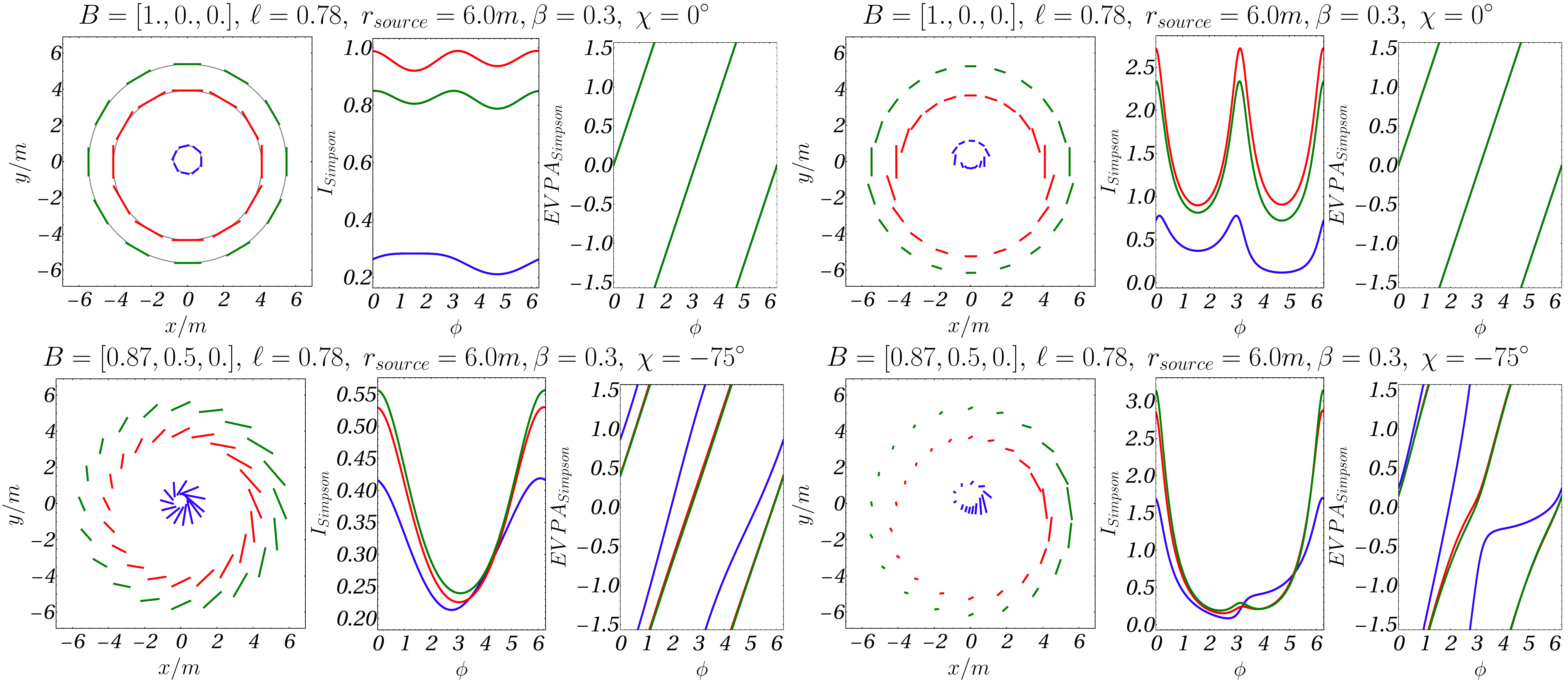}
    \caption{Polarization of the indirect images of order $k=1$ in the Simpson and Schwarzschild spacetimes at $r_{source}=6m$. The Simpson configuration  ($\ell=0.78$) is horizonless and has two photon spheres. Red and blue denote the outer and inner Simpson images, respectively, and green denotes the Schwarzschild image. The left and right
    groups of panels correspond to $i=20^{\circ}$ and $i=70^{\circ}$, respectively. Each group shows the polarization pattern on the observer's sky, followed by the azimuthal profiles of polarized intensity and EVPA. The observer is located at $r_{obs}=10^4m$.}
    \label{fig:SBHvsRBHS}
\end{figure}

\begin{figure}[h!]
    \centering
    \includegraphics[width=15.2cm]{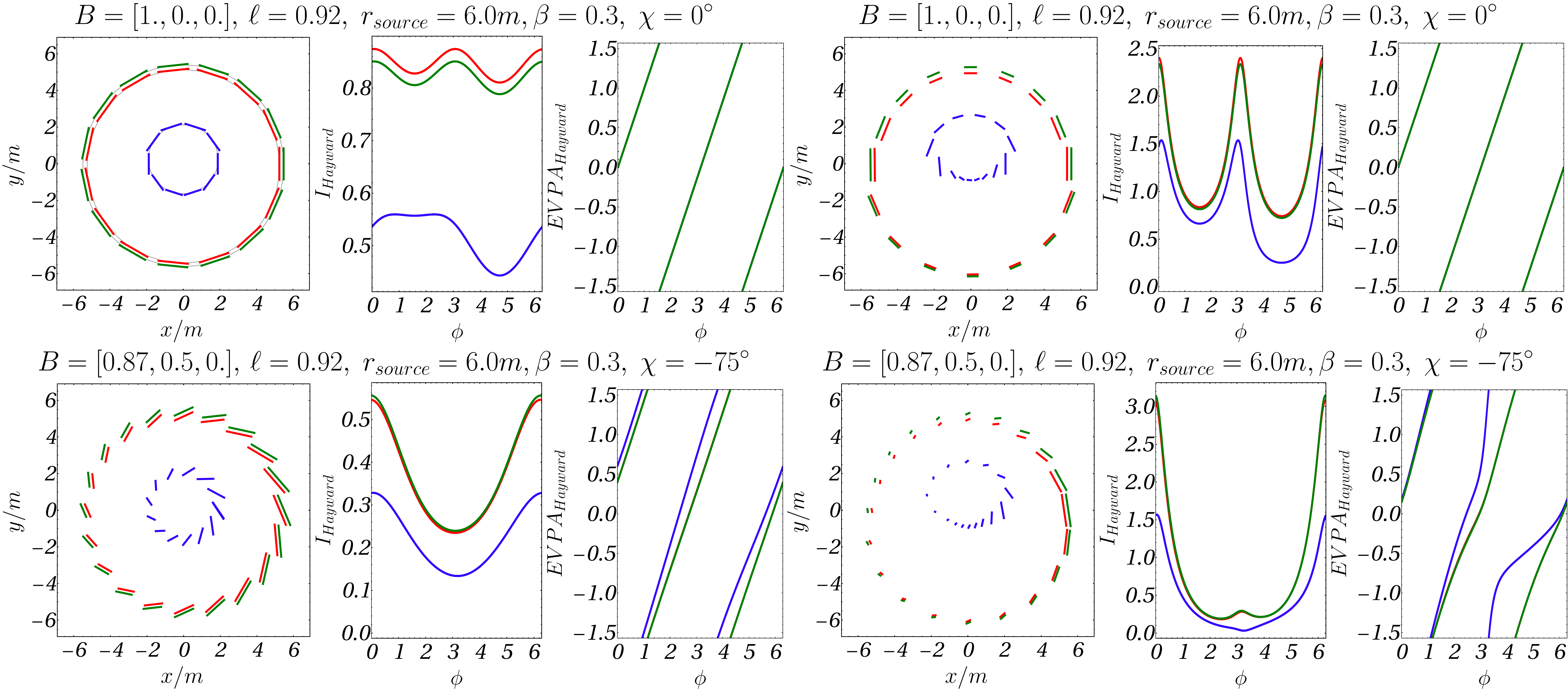}
\caption{Polarization of the indirect images of order $k=1$ in the Hayward and Schwarzschild spacetimes at $r_{source}=6m$. The Hayward configuration
    ($\ell=0.92$) is horizonless and has two photon spheres. Red and blue denote the outer and inner Hayward images, respectively, and green denotes the Schwarzschild image. The inclinations
    and panel layout are the same as in Fig.~\ref{fig:SBHvsRBHS}. The observer is located at $r_{obs}=10^4m$.}
    \label{fig:SBHvsRBHH}
\end{figure}

Figs.~\ref{fig:SBHvsRBHS} and~\ref{fig:SBHvsRBHH} show the azimuthal polarization profiles for the Simpson and Hayward spacetimes, respectively, alongside the corresponding Schwarzschild profiles. For the outer Hayward image, both the polarized intensity and the EVPA vary with azimuth much as they do in the Schwarzschild spacetime. The differences are more pronounced for the outer Simpson image, particularly in the polarized intensity. For a radial magnetic field, $B=(1,0,0)$, and a plasma velocity direction of $\chi=0^{\circ}$, the distinction between the two observables is especially clear. At both inclinations, the EVPA profile of the outer image in each regular spacetime nearly coincides with its Schwarzschild counterpart, even at azimuths where the polarized intensities differ.

\section{Polarization of the direct and indirect images in the Simpson spacetime}

Having compared the outer indirect image with its Schwarzschild counterpart, we now examine the polarization of the different lensed images of the same emitting ring. Within the equatorial ring model, the presence of two distinct images of order $k=1$ distinguishes the regular configurations studied in this work from a Schwarzschild black hole. However, the existence of inner images does not uniquely identify the spacetime, as they are a common feature of both the JNW naked singularity geometry \cite{Delijski:2023} and the regular compact object geometries under consideration. To examine what their polarization can reveal, we compare the azimuthal profiles of polarized intensity and EVPA for the direct image and the two indirect images. We focus on the Simpson spacetime and present the corresponding analysis for the Hayward spacetime in the Appendix.

We set the Simpson metric parameter to $\ell=0.78$, which describes a horizonless ultracompact object with two photon spheres. For the rings considered below, an observer at $i=20^{\circ}$ sees three images of each ring as a result of gravitational lensing by the compact object. These comprise one direct image of order $k=0$ and two indirect images of order $k=1$.

For each magnetic field configuration, we compare the three images as we vary the emission radius $r_{source}$ and the angle $\chi$ that specifies the direction of the plasma velocity. At fixed $(r_{source},\chi)$, the polarized intensity varies with the azimuth $\phi$ along each image. For each image, we denote the maximum of this azimuthal profile by $I(\chi)$ and plot it as a function of $\chi$ at fixed emission radius. The peak values reported in Table~\ref{table:theta_70_2} are denoted by $I^{\max}$.

\begin{figure}[b!]
    \centering
    \includegraphics[width=14.8cm]{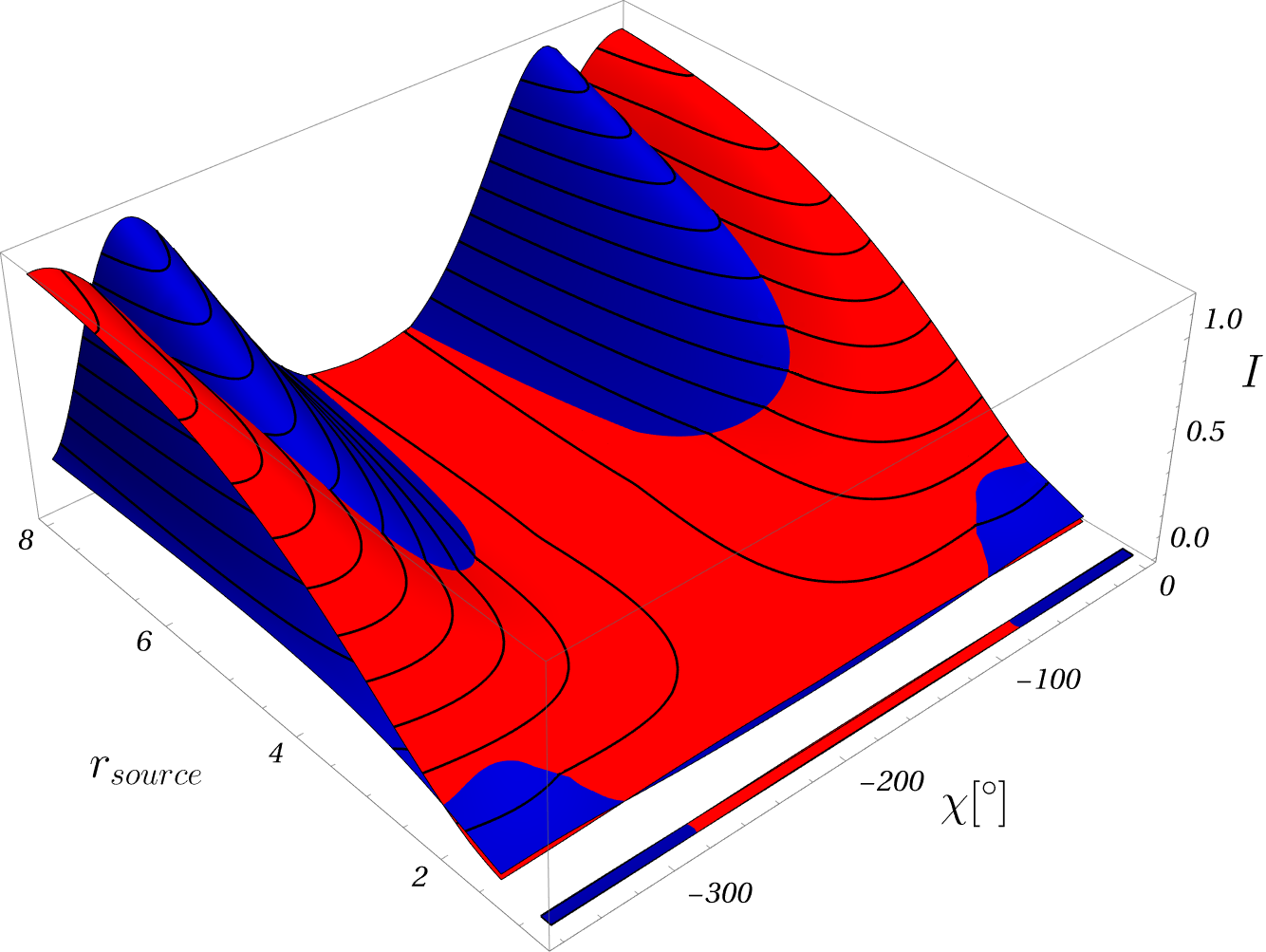}
    \caption{Polarized intensity of the inner (blue) and outer (red) indirect images of order $k=1$ as a function of $r_{source}$ and $\chi$ in the Simpson spacetime with parameter $\ell=0.78$. The magnetic field is $B=(1,0,0)$. The main surfaces correspond to emission outside the outer photon sphere. The narrow red and blue bands correspond to emission from the inner family of circular orbits, sampled between $r_{source}=0.84m$ and $r_{source}=0.91m$. The observer is located at $r_{obs}=10^4m$ and $i=20^{\circ}$.}
    \label{fig:k13Dgrid}
\end{figure}

We begin with a radial magnetic field, $B=(1,0,0)$. Figure~\ref{fig:k13Dgrid} shows how the relative brightness of the two indirect images varies with $r_{source}$ and $\chi$. At $r_{source}=7.5m$, the outer image is brighter when the plasma velocity is parallel or antiparallel to the magnetic field ($\chi=0^{\circ}$ or $-180^{\circ}$, respectively). The inner image is brighter near $\chi=-60^{\circ}$ and $\chi=-300^{\circ}$. At $r_{source}\simeq2m$, the inner image can be brighter when the plasma velocity is parallel to the field, whereas the outer image is brighter for antiparallel or perpendicular orientations.

Both emission radii lie outside the outer photon sphere. To interpret the narrow bands in Fig.~\ref{fig:k13Dgrid}, we also need the family of circular orbits inside the inner photon sphere. The two photon spheres lie at $r_{\rm ph}^{\rm in}\simeq0.9125m$ and $r_{\rm ph}^{\rm out}\simeq1.3971m$, respectively. There are no timelike circular orbits between them. The inner family of stable timelike circular orbits extends down to the zero-angular-momentum orbit at $r_{source}/m=\ell$. The dotted cyan curve in Fig. \ref{fig:image_type}(a) shows the radius of this orbit as a function of $\ell$. Of the orbits sampled in the narrow bands, the one at $r_{source}=0.91m$ lies just inside the inner photon sphere.

\begin{figure}[p]
    \centering
    \includegraphics[width=0.65\textwidth]{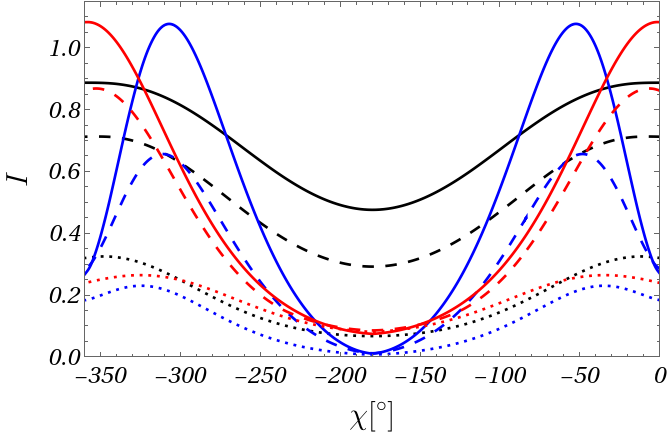}
    \caption{Polarized intensity as a function of $\chi$ for a radial magnetic field, $B=(1,0,0)$, in the Simpson spacetime. Black denotes the direct image, blue the inner indirect image and red the outer indirect image. Solid, dashed and dotted curves correspond to $r_{source}=7.5m$, $5m$ and $2.5m$, respectively. The observer is at $r_{obs}=10^4m$ and $i=20^{\circ}$, with $\ell=0.78$.}
    \label{fig:2DB100}
\end{figure}

Returning to emission outside the outer photon sphere, we include the direct image in the comparison. Figure~\ref{fig:2DB100} shows $I(\chi)$ for all three images at $r_{source}=2.5m$, $5.0m$ and $7.5m$. At each radius, all three images reach a minimum near $\chi=-180^{\circ}$, where the inner indirect image is the faintest. At $r_{source}=7.5m$, the inner and outer indirect images reach nearly equal peak intensities, although their peaks occur at different values of $\chi$. At $r_{source}=5m$, the outer image is brighter than the inner one for most values of $\chi$. At $r_{source}=2.5m$, the direct image attains the highest peak intensity of the three.

\begin{figure}[p]
    \centering
    \includegraphics[width=15.2cm]{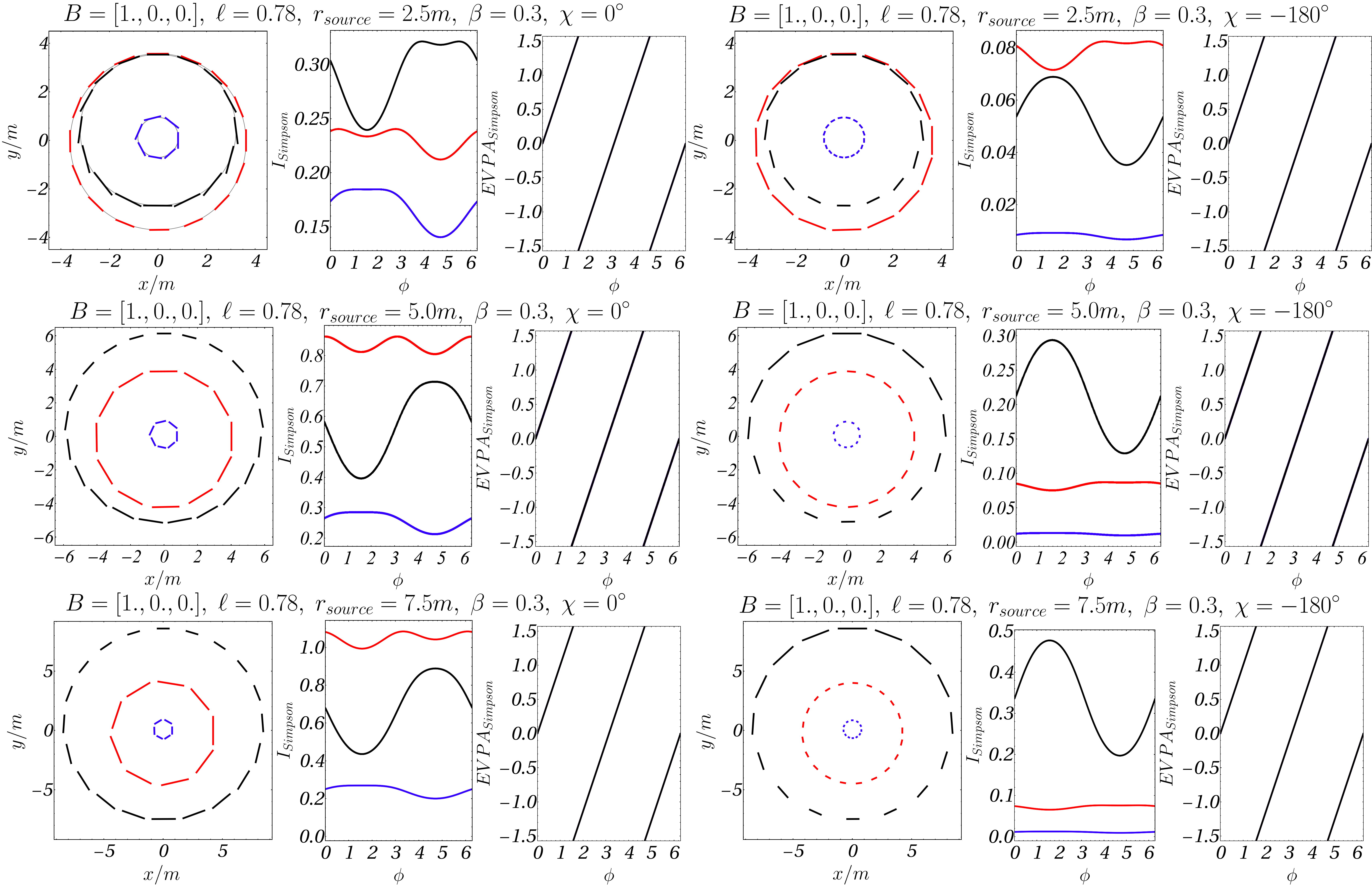}
    \caption{Polarization patterns and azimuthal profiles of polarized intensity and EVPA for a radial magnetic field, $B=(1,0,0)$, in the Simpson spacetime. Black denotes the direct image, blue the inner indirect image and red the outer indirect image. From top to bottom, $r_{source}=2.5m$, $5m$ and $7.5m$. The left and right groups of panels correspond to $\chi=0^{\circ}$ and $-180^{\circ}$, respectively. The observer is located at $r_{obs}=10^4m$ and $i=20^{\circ}$.}
    \label{fig:EVPAB100}
\end{figure}

The outer image at $r_{source}=7.5m$ reaches its maximum intensity at $\chi=0^{\circ}$ and its minimum at $\chi=-180^{\circ}$. We use these two directions to examine the azimuthal polarization profiles at all three radii. Figure~\ref{fig:EVPAB100} shows that, for both velocity directions and all three radii, the EVPA profiles of the direct and indirect images overlap within the plotting resolution, despite the differences in polarized intensity. The same figure shows how the direct image shifts relative to the two indirect images as the emission radius decreases. At $r_{source}=7.5m$ and $5m$, the direct image lies outside both indirect images. At $r_{source}=2.5m$, it lies between them. Along the upper arc, its outline nearly overlaps that of the outer indirect image, while the separation is clearer along the lower arc.

\begin{figure}[p]
    \centering
    \includegraphics[width=11cm]{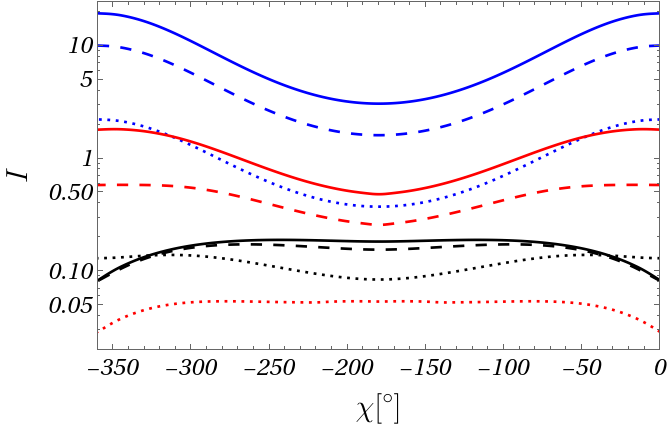}
    \caption{Polarized intensity as a function of $\chi$ for a vertical magnetic field, $B=(0,0,1)$, in the Simpson spacetime. Black denotes the direct image, blue the inner indirect image and red the outer indirect image. Solid, dashed and dotted curves correspond to $r_{source}=7.5m$, $5m$ and $2.5m$, respectively. The intensity is plotted on a logarithmic scale. The observer is at $r_{obs}=10^4m$ and $i=20^{\circ}$, with $\ell=0.78$.}
    \label{fig:B001izvadka}
\end{figure}

\begin{figure}[p]
    \centering
    \includegraphics[width=15.2cm]{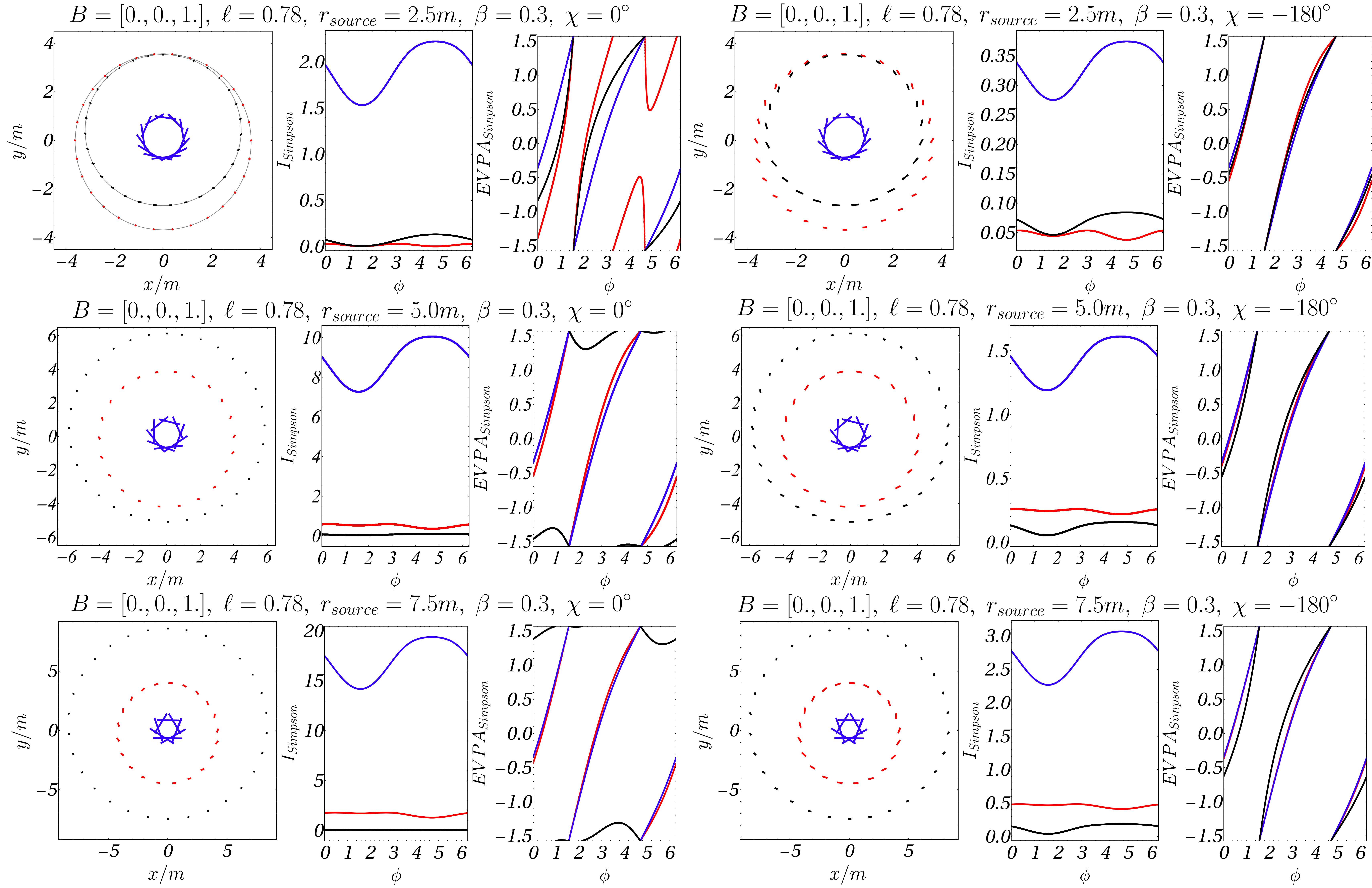}
    \caption{Polarization patterns and azimuthal profiles of polarized intensity and EVPA for a vertical magnetic field, $\mathbf{B}=(0,0,1)$, in the Simpson spacetime. The emission radii, velocity directions and colour convention are the same as in Fig.~\ref{fig:EVPAB100}. The observer is located at $r_{obs}=10^4m$ and $i=20^{\circ}$.}
    \label{fig:imagesizecomparison001}
\end{figure}

When the magnetic field is vertical, $B=(0,0,1)$, the inner indirect image is the brightest at all three radii throughout the plotted range of $\chi$. The intensities span several orders of magnitude, as shown on the logarithmic scale in Fig.~\ref{fig:B001izvadka}. The ordering of the other two images changes with radius. At $r_{source}=7.5m$ and $5m$, the outer indirect image is brighter than the direct image and has its minimum near $\chi=-180^{\circ}$. At $r_{source}=2.5m$, the direct image is brighter than the outer indirect image, whose minimum now lies near $\chi=0^{\circ}$. For the direct image, the minimum moves in the opposite direction, from near $\chi=0^{\circ}$ at $7.5m$ to near $\chi=-180^{\circ}$ at $2.5m$. Figure~\ref{fig:imagesizecomparison001} shows the corresponding azimuthal intensity and EVPA profiles.

\begin{figure}[p]
    \centering
    \includegraphics[width=11cm]{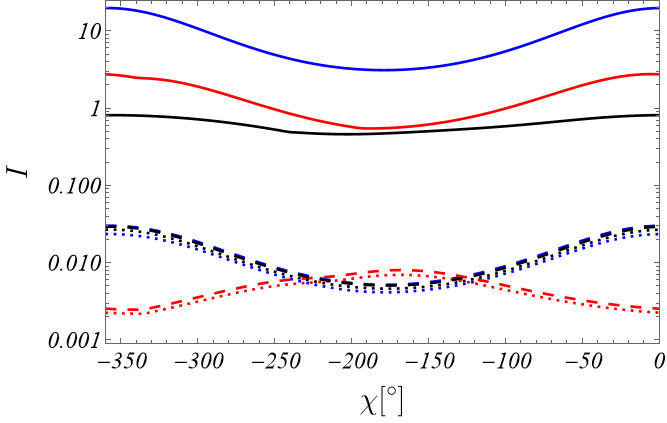}
    \caption{Polarized intensity as a function of $\chi$ for the mixed magnetic field $B=(0,0.87,0.5)$ in the Simpson spacetime. Black denotes the direct image, blue the inner indirect image and red the outer indirect image. Solid, dashed and dotted curves correspond to $r_{source}=7.5m$, $0.85m$ and $0.781m$, respectively. The intensity is plotted on a logarithmic scale. The observer is at $r_{obs}=10^4m$ and $i=20^{\circ}$, with $\ell=0.78$.}
    \label{fig:2DB008705}
\end{figure}

Finally, we consider a field with both azimuthal and vertical components, $B=(0,0.87,0.5)$. To examine the relative brightness closer to the central object, we compare the orbit at $r_{source}=7.5m$ with two orbits from the inner family, at $r_{source}=0.85m$ and $0.781m$ (Fig.~\ref{fig:2DB008705}). At $7.5m$, the inner indirect image is the brightest throughout the plotted range of $\chi$. All three images reach their highest intensities near $\chi=0^{\circ}$ (equivalently, $-360^{\circ}$) and their lowest intensities near $\chi=-180^{\circ}$. Close to the zero-angular-momentum orbit, reversing the plasma velocity changes which image is brightest. At $r_{source}=0.781m$, the direct image is brightest for $\chi=0^{\circ}$, while the outer indirect image is brightest for $\chi=-180^{\circ}$ at the same radius and field orientation.

\begin{figure}[p]
    \centering
    \includegraphics[width=15.2cm]{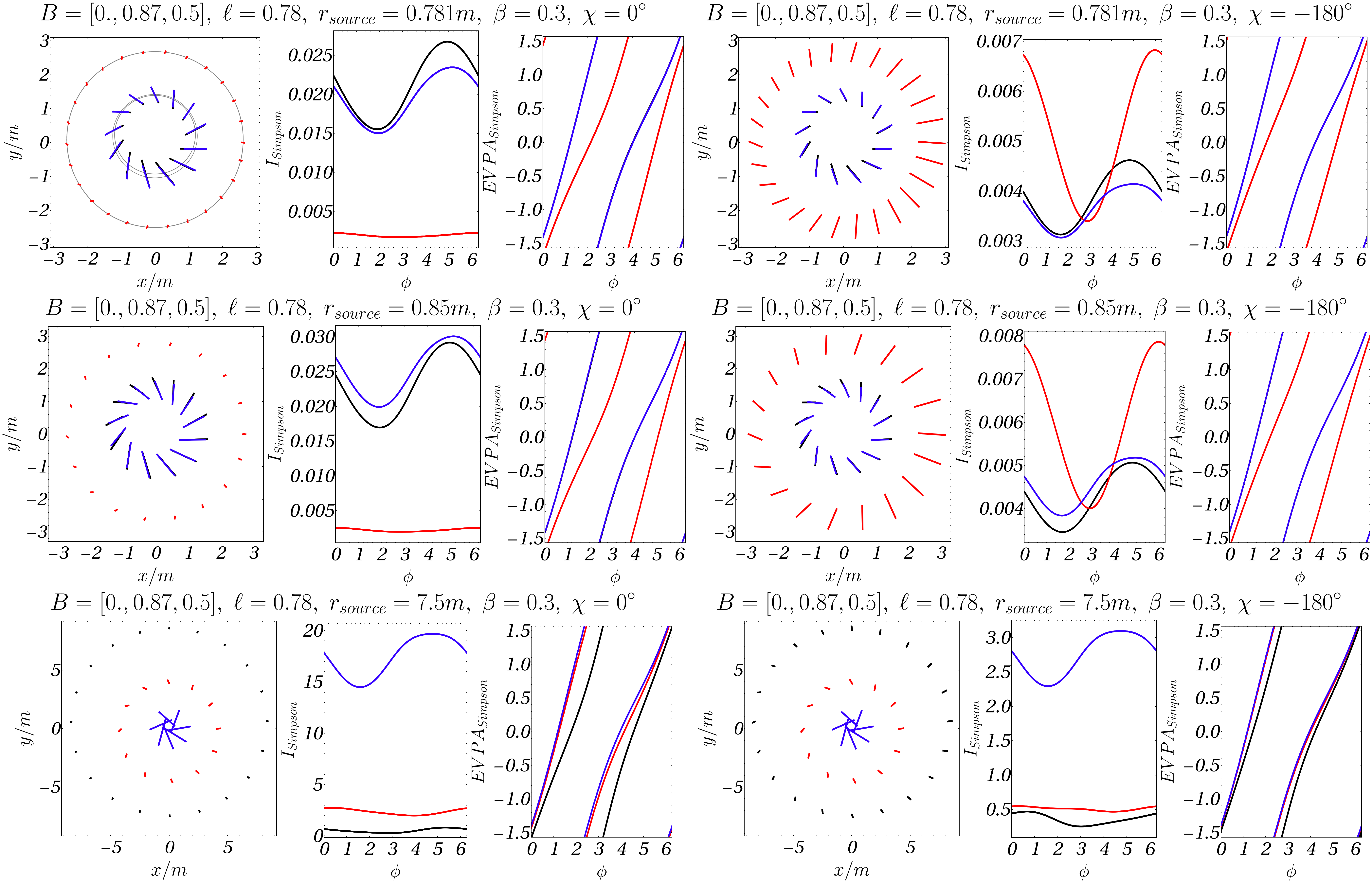}
    \caption{Polarization patterns and azimuthal profiles of polarized intensity and EVPA for the mixed magnetic field $B=(0,0.87,0.5)$ in the Simpson spacetime. From top to bottom, $r_{source}=0.781m$, $0.85m$ and $7.5m$. The velocity directions and colour convention are the same as in Fig.~\ref{fig:EVPAB100}. The observer is located at $r_{obs}=10^4m$ and $i=20^{\circ}$.}
    \label{fig:EVPAB008705}
\end{figure}

The EVPA profiles reveal a further feature of the mixed-field configuration (Fig.~\ref{fig:EVPAB008705}). At $r_{source}=0.85m$ and $0.781m$, the direct and inner indirect images have nearly identical EVPA profiles for both velocity directions shown. Their positions also coincide very closely which would lead to a cummulative effect for the polarized intensity on the observer's sky. The outer indirect image retains a distinct profile even as its brightness relative to the other images changes.

Table~\ref{table:theta_70_2} shows how the magnetic field orientation affects the peak polarized intensities of the two first-order images at fixed emission radius. At all four tabulated radii, the outer image has the higher peak for the radial field, while the inner image has the higher peak for the vertical and mixed fields. At $r_{source}=0.84m$, the outer image has a peak polarized intensity about 23 times that of the inner image for the radial field. For the vertical field at the same radius, the inner image has a peak about 13 times that of the outer image.

The relative brightness of an image is therefore insufficient to identify its order. At a fixed emission radius, changing the plasma velocity direction can make the outer first-order image brighter than the direct image while leaving their positions on the observer's sky unchanged. The EVPA profiles provide complementary information. For the radial field, all three images can have different polarized intensities and nearly coincident EVPA profiles (Fig.~\ref{fig:EVPAB100}). For the mixed field, the outer image retains a distinct EVPA profile at the two smallest radii for both velocity directions shown in Fig.~\ref{fig:EVPAB008705}. Interpreting the intensity and EVPA profiles alongside the image positions is therefore particularly important when associating a bright feature with a specific lensed image.

\begin{table}
    \centering
      \begin{tabular}{|c|c|c|c|}
       \hline
       \thead{$i = 20^{\circ}$, $\ell=0.78$}& 
       \thead{$B=(1,0,0)$}&
       \thead{$B=(0,0,1)$}&
       \thead{$B=(0,0.87,0.5)$}
          \\  \hline
          
         \multirow{2}{6em}{$r_{source}=6m$}   &  \thead{$I_{\mathrm{outer}}^{\max}=0.990$} &  \thead{$I_{\mathrm{outer}}^{\max}=1.03$} &  \thead{$I_{\mathrm{outer}}^{\max}=12.086$}
          \\  
         &  \thead{$I_{\mathrm{inner}}^{\max}=0.815$} &  \thead{$I_{\mathrm{inner}}^{\max}=13.7$} &  \thead{$I_{\mathrm{inner}}^{\max}=13.960$}
          \\  \hline
         \multirow{2}{6em}{$r_{source}=4m$}   &  \thead{$I_{\mathrm{outer}}^{\max}=0.677$} &  \thead{$I_{\mathrm{outer}}^{\max}=0.27$} &  \thead{$I_{\mathrm{outer}}^{\max}=5.994$}
          \\ 
          &  \thead{$I_{\mathrm{inner}}^{\max}=0.490$} &  \thead{$I_{\mathrm{inner}}^{\max}=6.61$} &  \thead{$I_{\mathrm{inner}}^{\max}=6.816$}
          \\  \hline
          \multirow{2}{7em}{$r_{source}=0.91m$}   & \thead{$I_{\mathrm{outer}}^{\max}=0.0553$} &  \thead{$I_{\mathrm{outer}}^{\max}=0.0022$} & 
           \thead{$I_{\mathrm{outer}}^{\max}=0.0097$}
          \\
          &  \thead{$I_{\mathrm{inner}}^{\max}=0.0069$} &  \thead{$I_{\mathrm{inner}}^{\max}=0.0240$} & 
                   \thead{$I_{\mathrm{inner}}^{\max}=0.04$}
          \\  \hline
          
           \multirow{2}{7em}{$r_{source}=0.84m$}   & \thead{$I_{\mathrm{outer}}^{\max}=0.1291$} &  \thead{$I_{\mathrm{outer}}^{\max}=0.0026$} & 
                   \thead{$I_{\mathrm{outer}}^{\max}=0.0078$}
          \\ 
           &  \thead{$I_{\mathrm{inner}}^{\max}=0.0056$} &  \thead{$I_{\mathrm{inner}}^{\max}=0.0341$} & 
                   \thead{$I_{\mathrm{inner}}^{\max}=0.029$}
          \\  \hline

       \end{tabular}
      \caption{Peak polarized intensities of the outer and inner indirect images of order $k=1$ for selected emission radii and magnetic field configurations in the Simpson spacetime. The observer is located at $r_{obs}=10^4m$.}
    \label{table:theta_70_2}
\end{table}

\section{Polarization of crescent-shaped images}

A distinct scenario for indirect images of order $k=1$ arises at sufficiently large values of the metric parameter $\ell$, when photon spheres are absent. In this regime, the inner and outer $k=1$ branches, which appeared as separate images in the preceding section, can join to form a single crescent-shaped image of the emitting ring. As discussed in Sect.~4, a crescent forms when the maximum of the deflection curve lies within the interval of deflection angles corresponding to order $k$. The crescent is then the highest-order image present for that source and observer, and images of order $k+1$ are absent. We examine the polarization of these crescents in the Simpson spacetime and present the corresponding results for the Hayward spacetime in the Appendix.

\begin{figure}[h]
    \centering
    \includegraphics[width=0.95\textwidth]{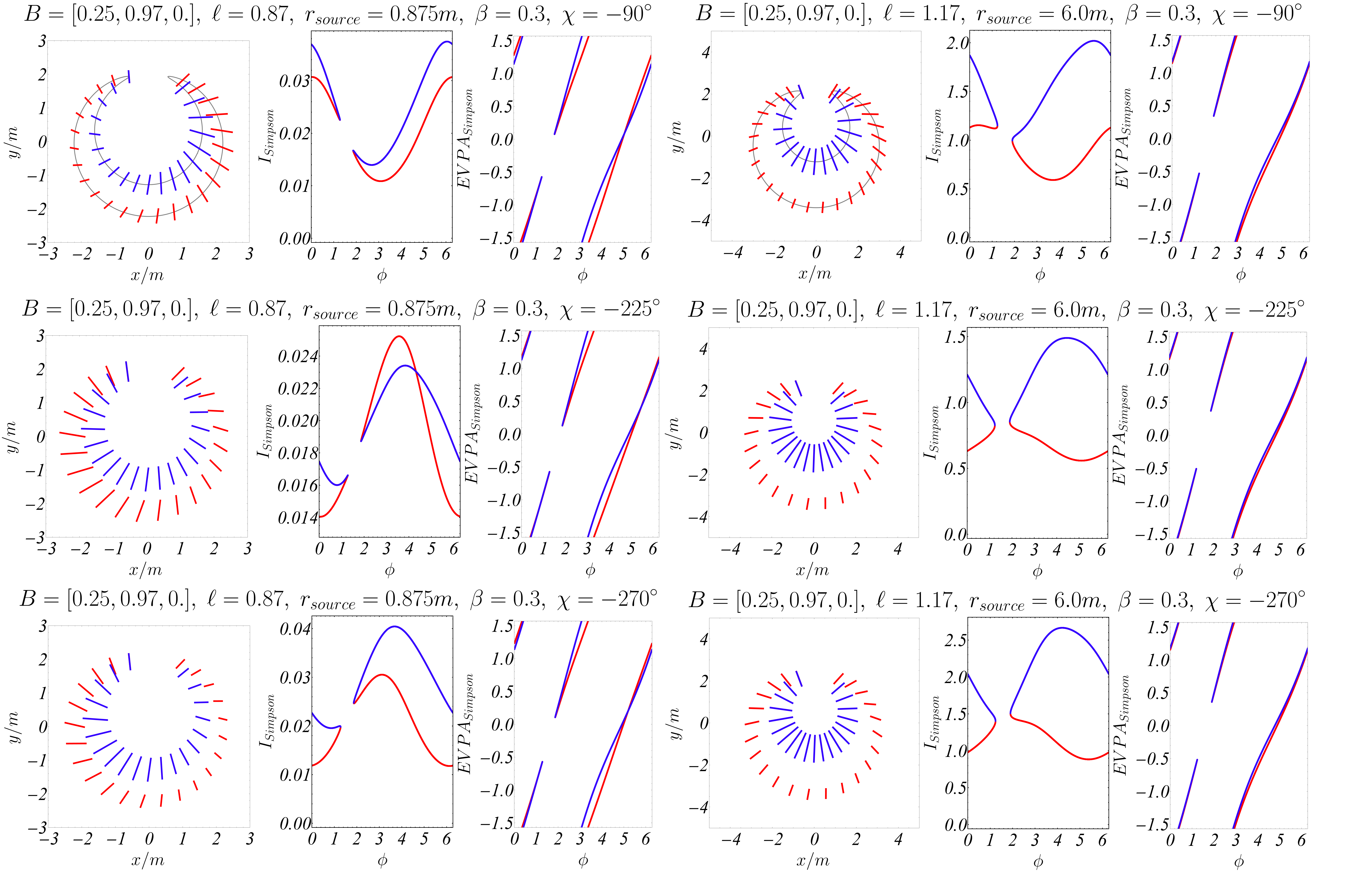}
    \caption{Polarization pattern, polarized intensity and EVPA of the indirect image of order $k=1$ for the same two emission radii $r_{source}$
    as in Fig. \ref{fig:EVPAB0710071}, with an equatorial magnetic field $B=(0.25, 0.97, 0.)$. The metric parameter $\ell$ and the plasma velocity direction are indicated above each panel. The branch colours are the same as in Fig. \ref{fig:EVPAB0710071}. The observer is located at $r_{obs}=10^4m$ and $i=20^{\circ}$.}
    \label{fig:EVPAB0250970}
\end{figure}

Whether the two branches join depends on the combination $(i, r_{source},\ell)$, where $i$ is the inclination of the observer. In the Simpson spacetime, the transition from two separate images to a single crescent can occur as the inclination $i$ increases, as the metric parameter $\ell$ increases, or as the emission radius $r_{source}$ decreases. At fixed $\ell$, a higher inclination shifts this transition to a larger emission radius $r_{source}$, as illustrated by the three inclinations in Fig.~\ref{fig:image_type}(a). At fixed $r_{source}$, a higher inclination shifts the transition to a smaller value of $\ell$. The range of $\ell$ consistent with a first-order crescent therefore depends on both the emission radius and the observer inclination.

Once the two branches have joined, further changes in the model parameters can cause the crescent to disappear. At fixed inclination, decreasing the emission radius alone or increasing $\ell$ alone causes the crescent of order $k$ to shrink gradually until it disappears at the critical combination $(i, r_{source},\ell)_{crit}$. Increasing the inclination $i$ affects the shape of the crescent differently. The image contracts in the upper half of the observer's sky and extends farther into the lower half. At $i = 89.9^\circ$, the crescent in the configuration considered lies entirely in the lower half of the sky, leaving the central region empty.

To examine how the polarization varies along the crescent, we fix the inclination at $i=20^{\circ}$ and select two emission radii $r_{source}$. At each radius, we choose a value of $\ell$ for which a first-order crescent forms. The smaller ring lies close to the zero-angular-momentum orbit $L=0$. For each configuration, we consider two magnetic fields $B$ and three directions of the plasma velocity $\chi$ per field. The comparison between the two rings therefore includes the combined variation in $r_{source}$ and $\ell$.

\begin{figure}[h!]
    \centering
    \includegraphics[width=0.95\textwidth]{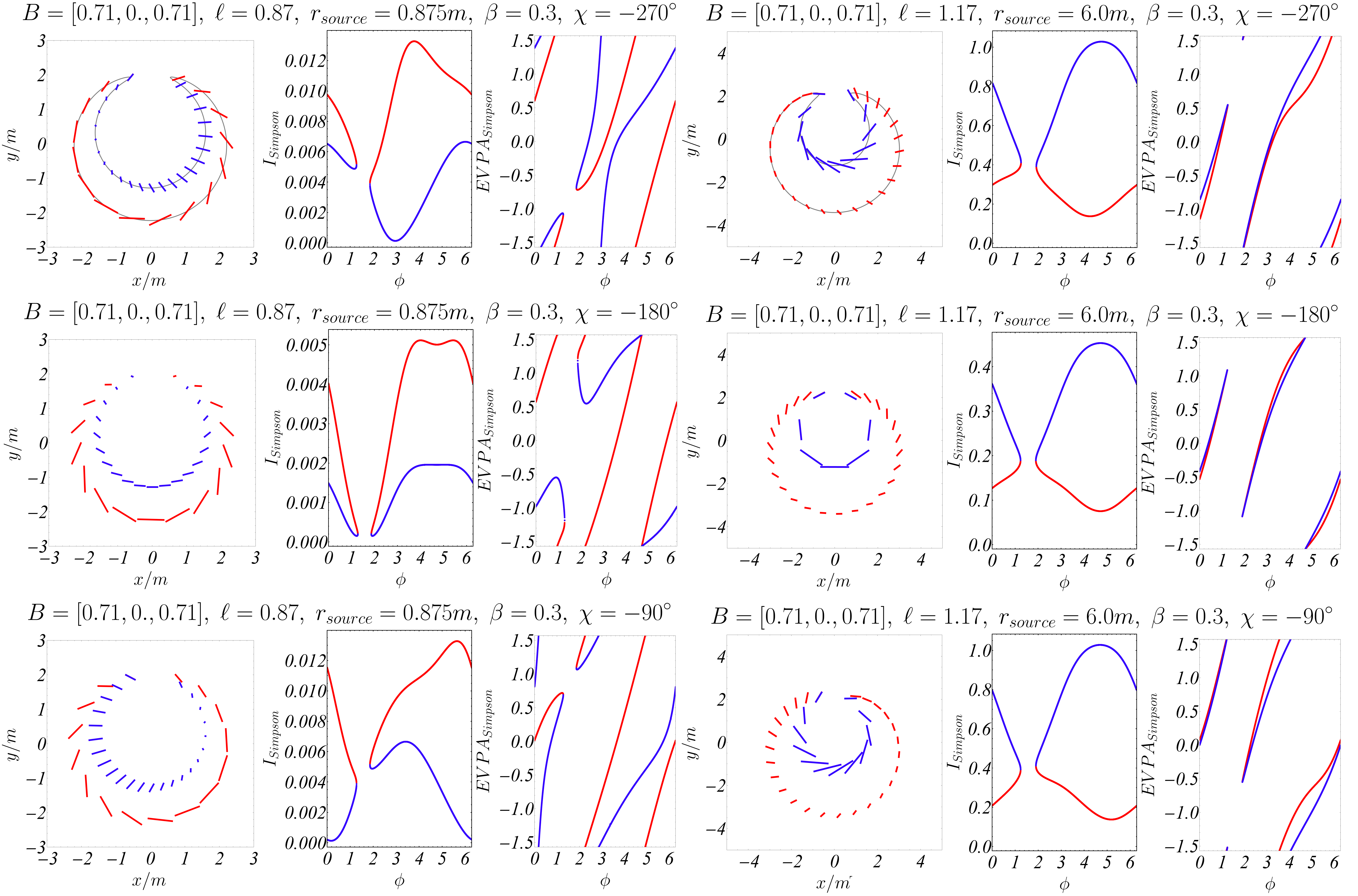}
    \caption{Polarization pattern, polarized intensity and EVPA of the indirect image of order $k=1$ for two crescent configurations in the Simpson
    spacetime. The left and right groups of panels correspond to the smaller and larger emission radii $r_{source}$, respectively. The magnetic field is $B=(0.71, 0, 0.71)$. The value of the metric parameter $\ell$ and the plasma velocity direction are indicated above each panel. Blue and red denote the inner and outer branches of the crescent, respectively. The observer is located at $r_{obs}=10^4m$ and $i=20^{\circ}$.}
    \label{fig:EVPAB0710071}
\end{figure}

Figs.~\ref{fig:EVPAB0250970} and~\ref{fig:EVPAB0710071} show the polarization pattern on the observer's sky together with the polarized intensity and EVPA profiles of the inner and outer branches. To make the polarization ticks visible at both emission radii, we use the display factor $h = 2.5 p_{rs}/I_{max}$, where $p_{rs} = A_{p}/19.8$ is a plot factor with $A_{p}$ being the length of the side of the frame for our square frames and $I_{max}$ denotes the maximum intensity across the image. The accompanying intensity profiles provide the quantitative comparison.

For the equatorial magnetic field $B=(0.25, 0.97, 0)$, the effect of the plasma velocity direction is particularly evident in the smaller ring. At $r_{source}=0.875$, the brightest region shifts along the crescent as $\chi$ decreases, while the lensed contour remains the same in all three examples shown in Fig.~\ref{fig:EVPAB0250970}. The relative peak intensities of the two branches also depend on the velocity direction. The outer branch (red) has the higher peak at $\chi=-225^\circ$, whereas the inner branch (blue) has the higher peak at $\chi=-90^\circ$ and $\chi=-270^\circ$. At $r_{source}=6m$, the inner branch has the higher peak for all three velocity directions shown. Its peak at $\chi=-270^\circ$ is the highest among the six configurations illustrated in Fig.~\ref{fig:EVPAB0250970} (bottom right). For this magnetic field, the peak polarized intensity reported in Table~\ref{table:sickletable} is approximately two orders of magnitude larger for the configuration at $r_{source}=6m$ than for the one at $r_{source}=0.875m$.

For the magnetic field with radial and vertical components, $B=(0.71, 0, 0.71)$, the polarized intensity profile is again more sensitive to the direction of the plasma velocity at the smaller emission radius. As illustrated in Fig.~\ref{fig:EVPAB0710071}, varying $\chi$ produces a more pronounced redistribution of polarized intensity along the crescent at $r_{source}=0.875m$ than at $r_{source}=6m$. The peak polarized intensity also depends on the magnetic field orientation. For each of the four configurations listed in Table~\ref{table:sickletable}, the peak is lower for the field with radial and vertical components than for the equatorial field $B=(0.25, 0.97, 0)$. 

The EVPA profiles show how the polarization direction responds to the same changes in $\chi$. For $B=(0.71, 0, 0.71)$, varying $\chi$ appreciably changes the orientation of the polarization ticks along the crescent at $r_{source}=0.875m$. At $r_{source}=6m$, the azimuthal EVPA profiles remain closer to one another for the three velocity directions shown. For the equatorial field $B=(0.25, 0.97, 0.)$, the EVPA varies less with $\chi$ at both radii than for the field with radial and vertical components, although the variation is again more pronounced at $r_{source}=0.875m$ than at $r_{source}=6m$.

For both magnetic fields, the configuration with the larger ring has the higher peak polarized intensity. The crescent associated with the ring near the zero-angular-momentum orbit, although fainter, is more sensitive to the direction of the plasma velocity. This sensitivity is evident both in the redistribution of polarized intensity along the crescent and in the variation of its azimuthal EVPA profile.

\begin{table}[h!]
    \centering
      \begin{tabular}{|c|c|c|}
       \hline
       \thead{$i = 20^{\circ}$}&
       \thead{$B = (0.25, 0.97, 0)$}&
       \thead{$B = (0.71, 0, 0.71)$}
          \\  \hline
         \thead{$r_{source}=6,$\,\,$\ell=1.17$}   &
         \thead{$I^{max}= 7.174 $}&
         \thead{$I^{max}= 2.045 $}
          \\  \hline
         \thead{ $r_{source}=4,$\,\,$\ell=1.13$}   &
         \thead{$I^{max}= 3.774$}&
         \thead{$I^{max}= 0.782$}
          \\  \hline
         \thead{ $r_{source}=1,$\,\,$\ell=0.901$}   &
         \thead{$I^{max}= 0.131$}&
         \thead{$I^{max}= 0.028 $}
          \\  \hline
         \thead{ $r_{source}=0.875,$\,\,$\ell=0.87$}   &
         \thead{$I^{max}= 0.082$}&
         \thead{$I^{max}= 0.019$}
          \\  \hline
       \end{tabular}
      \caption{Peak polarized intensity of the first-order crescent in the Simpson spacetime for the indicated emission radii $r_{source}$, metric parameters and magnetic fields. The observer is located at $r_{obs}=10^4m$.}
    \label{table:sickletable}
\end{table}

\section{Conclusion}

In this paper, we investigate the polarization properties of indirect images of a thin equatorial fluid ring orbiting regular compact objects motivated by effective theories of quantum gravity. Both geometries that we consider generalize the Schwarzschild spacetime in different ways. The Hayward spacetime describes a regular black hole or a regular horizonless compact object with a de Sitter core, while the Simpson-Visser metric also corresponds to a regular black hole or a horizonless particle-like object but with a Minkowski core. The transition in both cases is governed by a continuous metric parameter.
 
Throughout this work, we adopt a simple phenomenological model that describes the polarization properties of synchrotron radiation emitted by the magnetized plasma in the ring. We explore the morphology of the images formed on the observer's sky and simulate the polarized intensity and the direction of polarization along each image. The indirect images that we study in this paper exhibit distinct morphologies that can help distinguish these objects from a Schwarzschild black hole. Depending on the configuration, first-order images may appear as a pair of distinct images, merge into a single crescent-shaped image, or be absent altogether.
 
The morphology of the indirect images, although different from that observed in the Schwarzschild spacetime, is not unique to regular geometries. These features can also occur in other theoretical spacetimes, such as those containing naked singularities. We therefore compare the polarization properties of the outer indirect images with those of their Schwarzschild counterparts. For the configurations considered, we show that the outer indirect images of order $k=1$ in the regular spacetimes are smaller than their Schwarzschild counterparts at the same emission radius. However, the difference in apparent size is small, particularly for the Hayward spacetime, and may be difficult to resolve with current observational capabilities. The comparison with the reference Schwarzschild model is performed for configurations in which the inner indirect image is fainter than the outer one, potentially obscuring the characteristic double-image structure. While the polarization properties of the outer indirect image in the Hayward spacetime closely resemble those of its Schwarzschild counterpart, more pronounced differences arise in the Simpson-Visser spacetime, particularly in the polarized intensity. For certain magnetic field configurations and plasma velocity directions, appreciable differences in the polarized intensity persist even when the corresponding EVPA profiles nearly coincide.

We further compare the polarized intensity and EVPA profiles of the direct image in each regular spacetime with those of the two indirect images. We find that the magnetic field configuration and the direction of plasma motion play a crucial role in determining the relative intensities of the three images. Their relative brightness also depends on the emission radius. As the emission radius decreases, the apparent size of the direct image decreases more rapidly than that of the inner indirect image. Consequently, the two images may overlap on the observer's sky. For certain magnetic field configurations and plasma velocity directions, their EVPA profiles also nearly coincide, potentially enhancing the observed polarized intensity through superposition.

We analyze how crescent-shaped images are affected by changes in the direction of the plasma velocity for different magnetic field configurations. We show that the relative intensities of the two branches of the crescent depend strongly on the magnetic field configuration at smaller emission radii. At larger emission radii, changes in the plasma velocity direction lead to more pronounced variations in the absolute polarized intensities. In this case, the relative brightness of the two branches remains nearly constant. Furthermore, the azimuthal EVPA profiles are particularly sensitive to the direction of the plasma velocity when the magnetic field has a vertical component, especially at smaller emission radii. This dependence is considerably weaker for the predominantly azimuthal equatorial magnetic field considered here. Such correlations may prove useful in constraining the orientation of the magnetic field around regular compact objects.

\section{Appendix}

We extend the polarization analysis to the Hayward spacetime, beginning with the configurations in which the inner and outer first-order images are distinct. We fix the metric parameter at $\ell=0.94$, which corresponds to a horizonless ultracompact particle-like object with two photon spheres. We compare the polarized intensities and EVPA profiles of the direct image of order $k=0$ and the two indirect images of order $k=1$ for radial, azimuthal and vertical magnetic fields.

\begin{figure}[p]
    \centering
    \includegraphics[width=9cm]{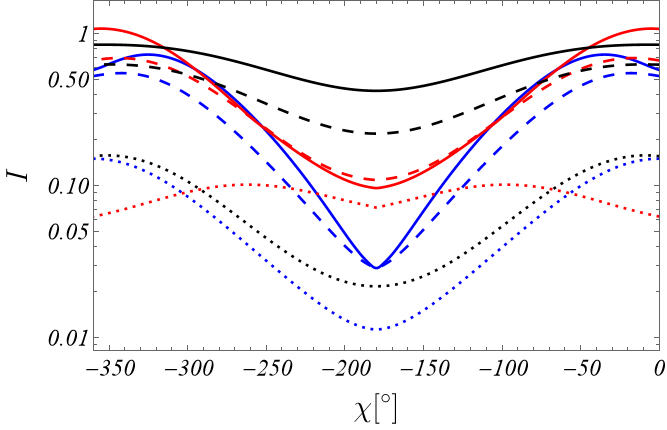}
    \caption{Polarized intensity of the direct (black), outer indirect (red) and inner indirect (blue) images as a function of the plasma velocity direction in the Hayward spacetime for $B=({1,0,0})$. The solid, dashed and dotted lines correspond to $r_{source}=7.5m$, $5m$ and $2.5m$, respectively. The intensity is plotted on a logarithmic
scale. The observer is located at $r_{obs}=10^{4}m$ and $i=20^{\circ}$, while the metric parameter is $\ell=0.94$.}
    \label{fig:2DB100hayward}
\end{figure}

\begin{figure}[p]
    \centering
    \includegraphics[width=0.95\textwidth]{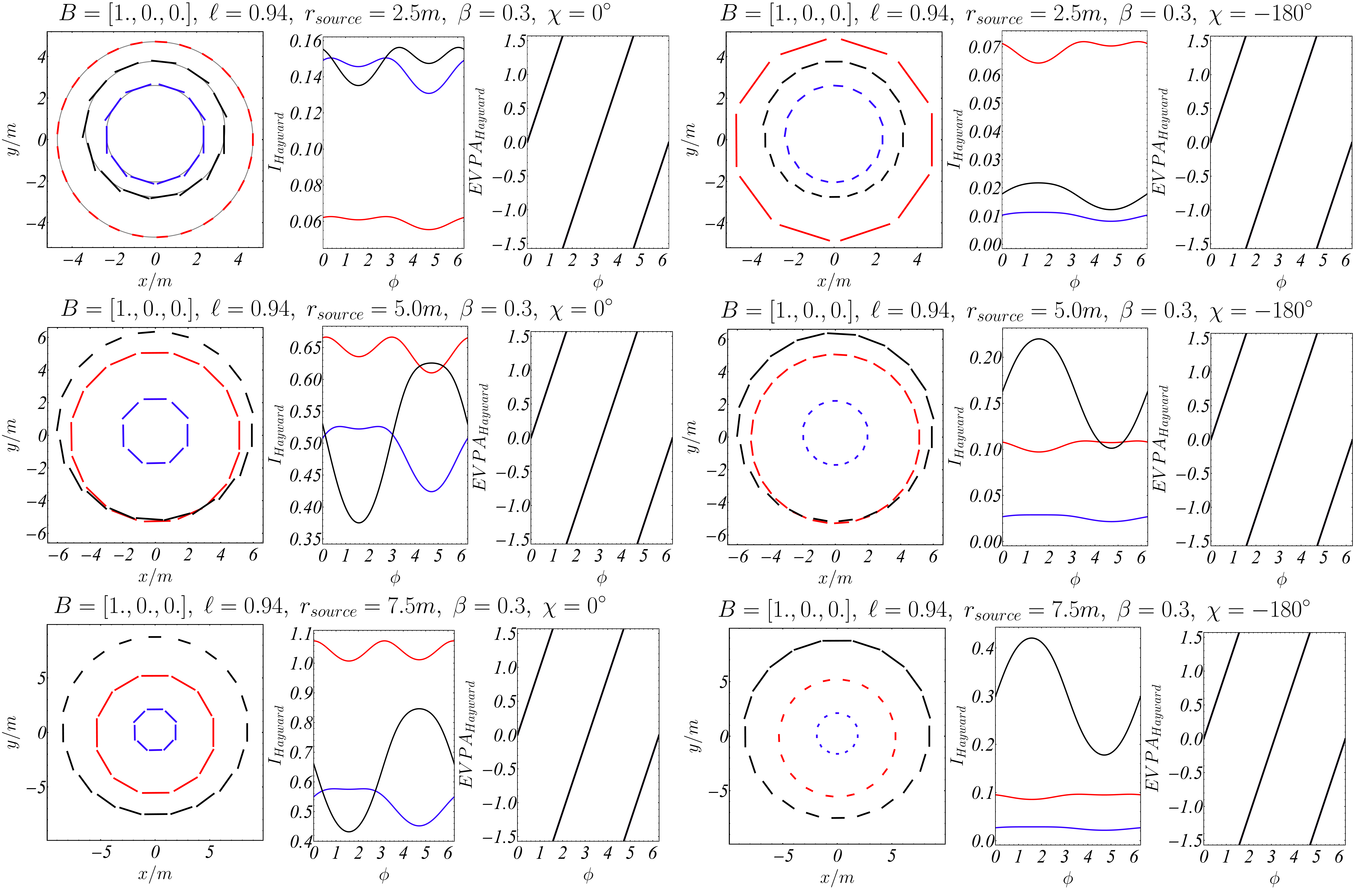}
    \caption{Polarized intensity and EVPA profiles of the direct (black), outer indirect (red) and inner indirect (blue) images for the radial magnetic field in the Hayward spacetime. The left and right panels correspond to plasma velocity directions $\chi=0^{\circ}$ and $\chi=-180^{\circ}$, respectively. The observer is located at $r_{obs}=10^{4}m$ and $i=20^{\circ}$.}
    \label{fig:imagesizecomparison100hayward}
\end{figure}

For the radial magnetic field $B= (1,0,0)$, Fig.~\ref{fig:2DB100hayward} shows the polarized intensity as a function of the plasma velocity direction for three emission radii. The direct and inner indirect images reach their minimum intensity near $\chi=-180^\circ$ at all three radii. The outer indirect image follows the same trend at the two larger radii. At $r_{source}=2.5m$, its minimum occurs at $\chi=0^\circ$ and $\chi=-360^\circ$, which represent the same velocity direction. At $\chi=-180^\circ$, the inner indirect image is the faintest of the three at each radius. Figure~\ref{fig:imagesizecomparison100hayward} shows the corresponding azimuthal intensity and EVPA profiles for the two selected velocity directions. As in the Simpson spacetime, the EVPA profiles of all three images coincide for the configurations shown.

\begin{figure}[p]
    \centering
    \includegraphics[width=9cm]{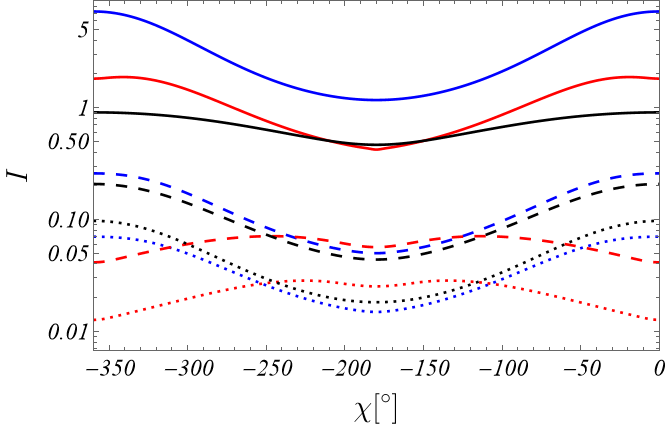}
    \caption{Polarized intensity of the direct (black), outer indirect (red) and inner indirect (blue) images as a function of the plasma velocity direction in the Hayward spacetime for $B=({0,1,0})$. The solid, dashed and dotted lines correspond to $r_{source}=7.5m$, $2.25m$ and $1.7m$, respectively. The intensity is plotted on a logarithmic
scale. The observer is located at $r_{obs}=10^{4}m$ and $i=20^{\circ}$, while the metric parameter is $\ell=0.94$.}
    \label{fig:2DB010hayward}
\end{figure}

\begin{figure}[p]
    \centering
    \includegraphics[width=0.99\textwidth]{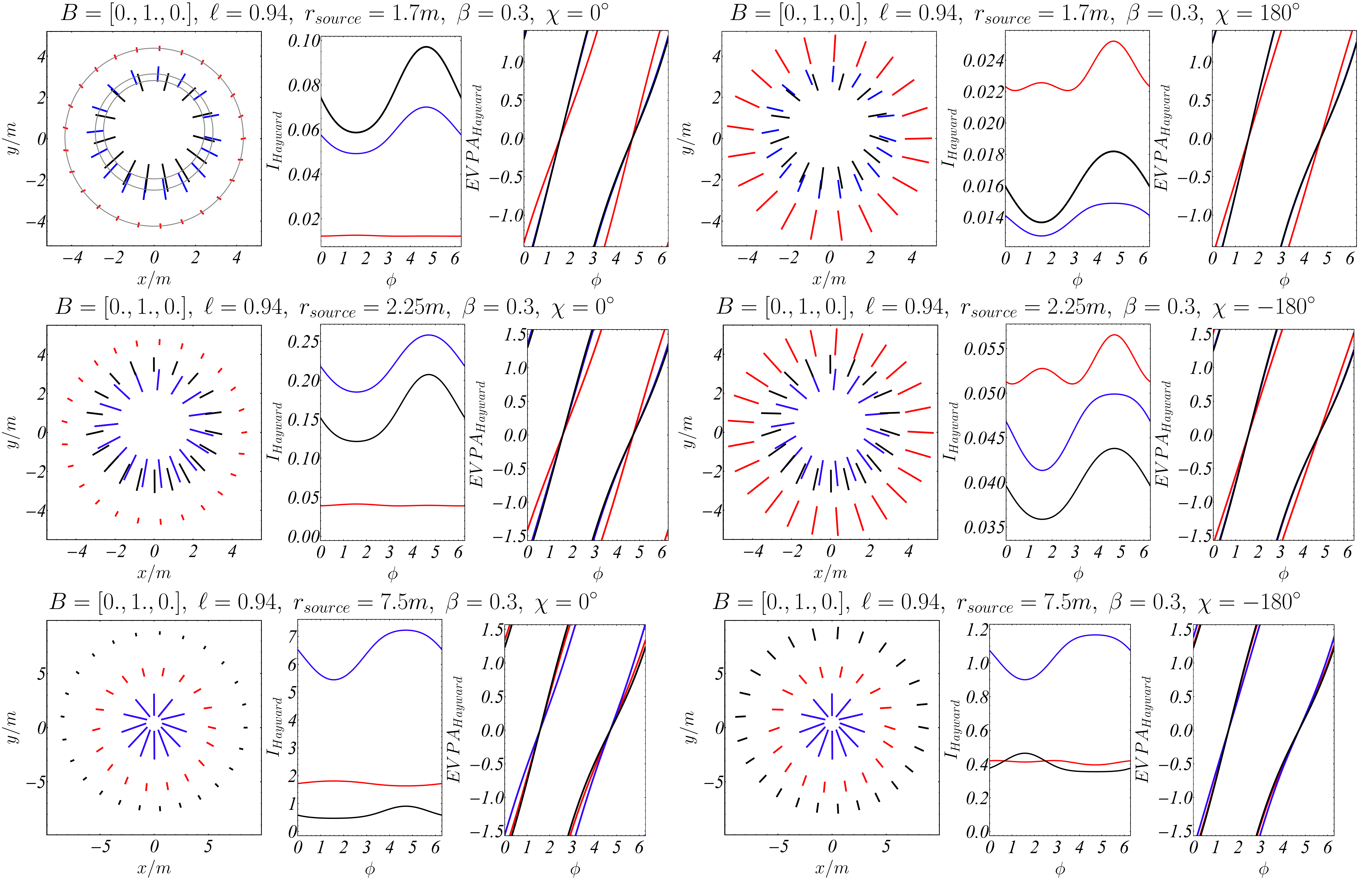}
    \caption{Polarized intensity and EVPA profiles of the direct (black), outer indirect (red) and inner indirect (blue) images for the azimuthal magnetic field in the Hayward spacetime. The left and right panels correspond to plasma velocity directions $\chi=0^{\circ}$ and $\chi=-180^{\circ}$, respectively. The observer is located at $r_{obs}=10^{4}m$ and $i=20^{\circ}$.}
    \label{fig:imagesizecomparison010hayward}
\end{figure}

For the azimuthal magnetic field $B=(0,1,0)$, the direct and inner indirect images again reach their minimum intensity near $\chi=-180^\circ$ at all three radii (Fig.~\ref{fig:2DB010hayward}). For the outer indirect image, the minimum lies near this direction at $r_{source}=7.5m$ and shifts to the equivalent directions $\chi=0^\circ$ and $\chi=-360^\circ$ at $r_{source}=2.25m$ and $r_{source}=1.7m$. The brightness ordering also depends on the emission radius and velocity direction. At $\chi=0^\circ$, the direct image is fainter than both indirect images at the largest radius and brighter than both at the smallest. The EVPA profiles of the three images differ at the largest radius, while those of the direct and inner indirect images nearly coincide at the smallest radius (Fig.~\ref{fig:imagesizecomparison010hayward}).

\begin{figure}[p]
    \centering
    \includegraphics[width=9cm]{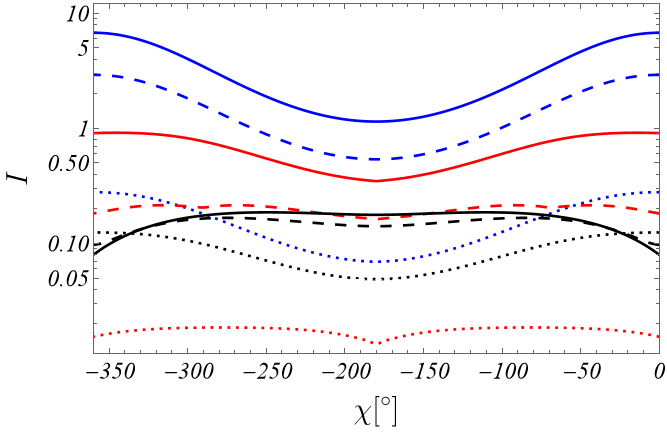}
    \caption{Polarized intensity of the direct (black), outer indirect (red) and inner indirect (blue) images as a function of the plasma velocity direction in the Hayward spacetime for $B=({0,0,1})$. The solid, dashed and dotted lines correspond to $r_{source}=7.5m$, $5.0m$ and $2.5m$, respectively. The intensity is plotted on a logarithmic
scale. The observer is located at $r_{obs}=10^{4}m$ and $i=20^{\circ}$, while the metric parameter is $\ell=0.94$.}
    \label{fig:2DB001hayward}
\end{figure}

\begin{figure}[p]
    \centering
    \includegraphics[width=0.99\textwidth]{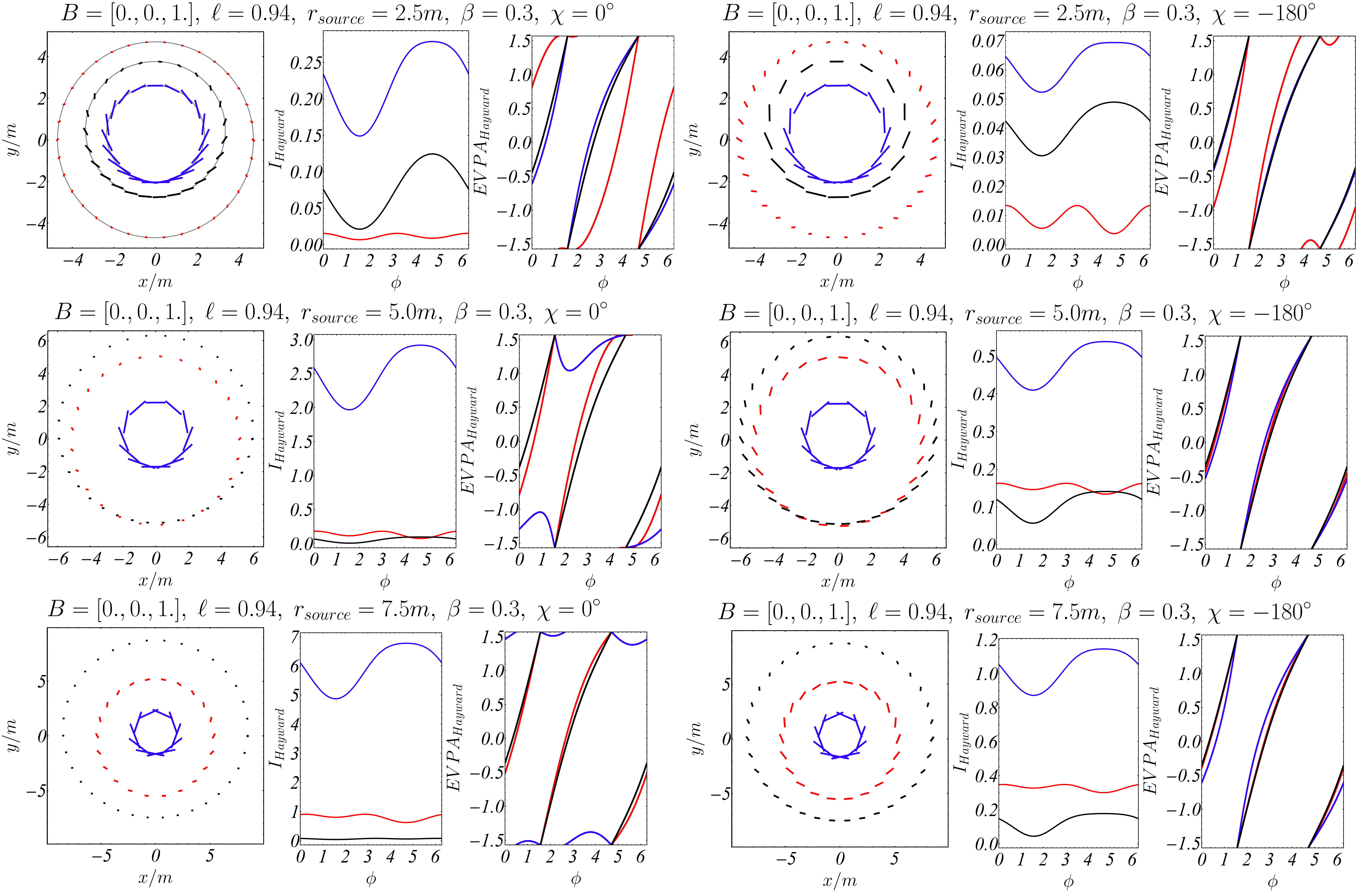}
    \caption{Polarized intensity and EVPA profiles of the direct (black), outer indirect (red) and inner indirect (blue) images for the vertical magnetic field in the Hayward spacetime. The left and right panels correspond to plasma velocity directions $\chi=0^{\circ}$ and $\chi=-180^{\circ}$, respectively. The observer is located at $r_{obs}=10^{4}m$ and $i=20^{\circ}$.}
    \label{fig:imagesizecomparison001hayward}
\end{figure}

For the vertical magnetic field $B=(0,0,1)$, both indirect images have an intensity minimum near $\chi=-180^\circ$ at $r_{source}=7.5m$ (Fig.~\ref{fig:2DB001hayward}). At each of the three radii, the inner indirect image is brighter than the outer one throughout the range of velocity directions shown. As the emission radius decreases, the EVPA profiles of the direct and inner indirect images approach one another for the two velocity directions illustrated in Fig.~\ref{fig:imagesizecomparison001hayward}.

Table~\ref{table:theta_70_2_Hayward} compares the peak polarized intensities of the two indirect images at four emission radii. For both the azimuthal and vertical fields, the inner image has the higher peak at every radius listed. For the radial field, the outer image has the higher peak at the two larger radii, although the peaks are nearly equal at the intermediate radius of $r_{source}=4m$. At the two smaller radii, the inner image has the higher peak.

\begin{figure}[]
    \centering
    \includegraphics[width=0.99\textwidth]{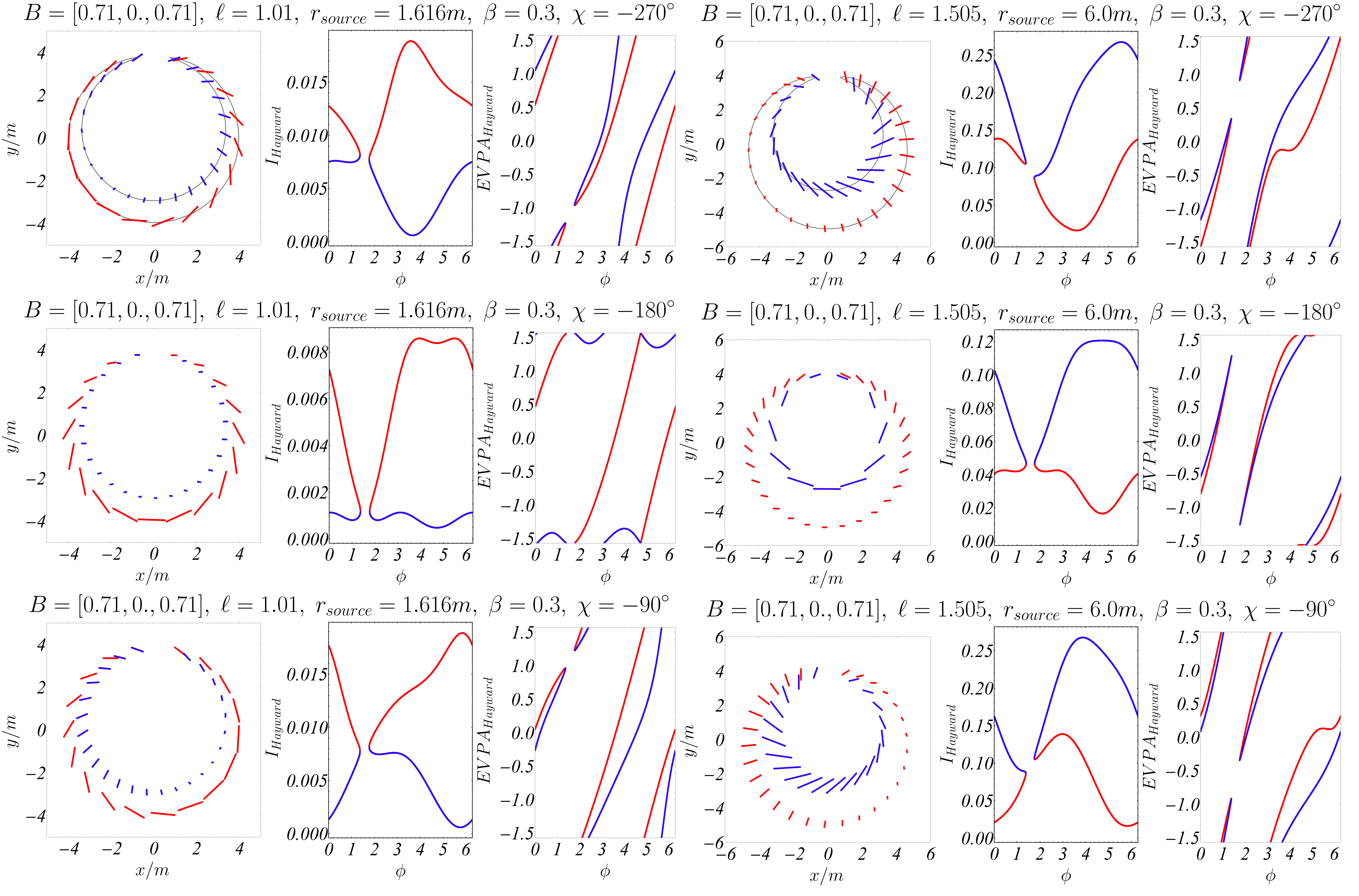}
    \caption{Polarized intensity and EVPA along the inner (blue) and outer (red) branches of the crescent-shaped image of order $k=1$ in the Hayward spacetime for $B=(0.71, 0, 0.71)$. The left and right groups of panels correspond to the smaller and larger emission radii, respectively. The metric parameter and plasma velocity direction are indicated above each group. The observer is located at $r_{obs}=10^{4}m$ and $i=20^{\circ}$.}
    \label{fig:EVPAHB0710071}
\end{figure}

\begin{figure}[h!]
    \centering
    \includegraphics[width=0.99\textwidth]{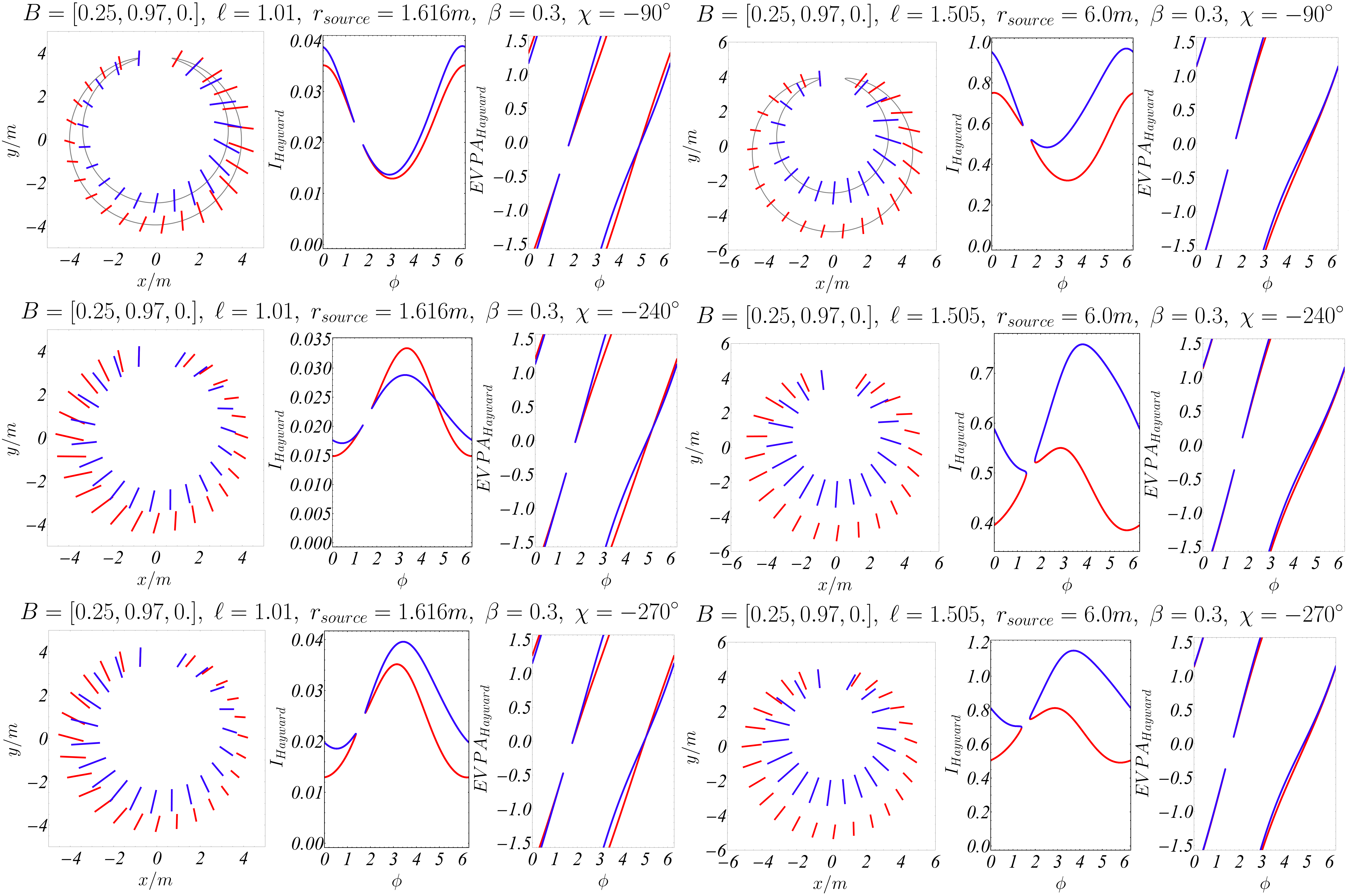}
    \caption{Polarized intensity and EVPA along the inner (blue) and outer (red) branches of the crescent-shaped image of order $k=1$ in the Hayward spacetime for $B=(0.25, 0.97, 0.)$. The left and right groups of panels correspond to the smaller and larger emission radii, respectively. The metric parameter and plasma velocity direction are indicated above each group. The observer is located at $r_{obs}=10^{4}m$ and $i=20^{\circ}$.}
    \label{fig:EVPAHB0250970}
\end{figure}

We next consider configurations in which the two first-order branches join to form a crescent. Figs~\ref{fig:EVPAHB0710071} and~\ref{fig:EVPAHB0250970} show how the polarized intensity and EVPA vary along the crescent for three directions of the plasma velocity. As in the Simpson spacetime, the peak polarized intensity is higher for the equatorial field than for the field with radial and vertical components at every configuration listed in Table~\ref{table:sickletablehayward}. For both fields, the peak increases across the tabulated configurations as the emission radius and metric parameter increase together.

In summary, the relative peak polarized intensities of the inner and outer first-order images provide a way to compare the Hayward and Simpson configurations at a common emission radius. This comparison complements the result of Sect.~5, where the outer Hayward image was found to closely resemble its Schwarzschild counterpart in both polarized intensity and EVPA. For a radial magnetic field at $r_{source}=4m$, the outer peak exceeds the inner peak by about 0.5 per cent in the Hayward configuration and by about 38 per cent in the Simpson configuration. For a vertical field at the same radius, the inner image has the higher peak in both geometries (Tables~\ref{table:theta_70_2}) and \ref{table:theta_70_2_Hayward}. At this radius, the radial field produces a larger difference between the two peak intensities in the Simpson configuration than in the Hayward configuration. With a vertical field, the inner image reaches the higher peak in both geometries.

\begin{table}
    \centering
      \begin{tabular}{|c|c|c|c|}
       \hline
       \thead{$i = 20^{\circ}$, $\ell=0.94$}& 
       \thead{$B = (1, 0, 0)$}&
       \thead{$B = (0, 0, 1)$}&
       \thead{$B = (0, 1, 0)$}
          \\  \hline
          
         \multirow{2}{6em}{$r_{source}=6m$}   &  \thead{$I_{outer}^{max}=0.891$} &  \thead{$I_{outer}^{max}=0.416$} &  \thead{$I_{outer}^{max}=1.207$}
          \\  
         &  \thead{$I_{inner}^{max}=0.630$} &  \thead{$I_{inner}^{max}=4.396$} &  \thead{$I_{inner}^{max}=4.847$}
          \\  \hline
         \multirow{2}{6em}{$r_{source}=4m$}   &  \thead{$I_{outer}^{max}=0.437$} &  \thead{$I_{outer}^{max}=0.097$} &  \thead{$I_{outer}^{max}=0.450$}
          \\ 
          &  \thead{$I_{inner}^{max}=0.435$} &  \thead{$I_{inner}^{max}=1.609$} &  \thead{$I_{inner}^{max}=1.962$}
          \\  \hline
          \multirow{2}{7em}{$r_{source}=1.9m$}   & \thead{$I_{outer}^{max}=0.040$} &  \thead{$I_{outer}^{max}=0.008$} & 
           \thead{$I_{outer}^{max}=0.040$}
          \\
          &  \thead{$I_{inner}^{max}=0.052$} &  \thead{$I_{inner}^{max}=0.069$} & 
                   \thead{$I_{inner}^{max}=0.116$}
          \\  \hline
          
           \multirow{2}{7em}{$r_{source}=1.6m$}   & \thead{$I_{outer}^{max}=0.024$} &  \thead{$I_{outer}^{max}=0.005$} & 
                   \thead{$I_{outer}^{max}=0.025$}
          \\ 
           &  \thead{$I_{inner}^{max}=0.032$} &  \thead{$I_{inner}^{max}=0.026$} & 
                   \thead{$I_{inner}^{max}=0.056$}
          \\  \hline

       \end{tabular}
      \caption{Peak polarized intensities of the outer and inner indirect images in the Hayward spacetime for the indicated emission radii $r_{source}$ and magnetic fields. The observer is located at $r_{obs}=10^4m$.}
    \label{table:theta_70_2_Hayward}
\end{table}

\begin{table}[h!]
    \centering
      \begin{tabular}{|c|c|c|}
       \hline
       \thead{$i = 20^{\circ}$}& 
       \thead{$B = (0.25, 0.97, 0)$}&
       \thead{$B = (0.71, 0., 0.71)$}
          \\  \hline       
         \thead{$r_{source}=6m,$\,\,$\ell=1.505$}   &  
         \thead{$I^{max}= 2.770 $}& 
         \thead{$I^{max}= 0.378 $}
          \\  \hline
                   \thead{ $r_{source}=4m,$\,\,$\ell=1.389$}   &
                   \thead{$I^{max}= 1.185$}&  
                   \thead{$I^{max}= 0.147$}
          \\  \hline
                   \thead{ $r_{source}=2m,$\,\,$\ell=1.115$}   & 
                   \thead{$I^{max}= 0.144$}&  
                   \thead{$I^{max}= 0.045$} 
          \\  \hline
                   \thead{ $r_{source}=1.616m,$\,\,$\ell=1.01$}   & 
                   \thead{$I^{max}= 0.064$} &   
                   \thead{$I^{max}= 0.023$} 
          \\  \hline

       \end{tabular}
      \caption{Peak polarized intensity of the first-order crescent in the Hayward spacetime for the indicated emission radii $r_{source}$, metric parameters and magnetic fields. The observer is located at $r_{obs}=10^4m$.}
    \label{table:sickletablehayward}
\end{table}

\section*{Acknowledgments}
We gratefully acknowledge support from the Bulgarian National Science Fund (NSF) under Grant KP-06-DV/8 within the funding programme “VIHREN–2024”.

\end{document}